\documentclass[]{aa} 
\usepackage{graphicx}
\usepackage{txfonts}
\usepackage{pgfplotstable}
\usepackage[]{hyperref}

\newcommand{\orcid}[1]{\href{https://orcid.org/#1}{\includegraphics[width=10pt]{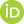}}}
\newcommand{\gaia}{{\em Gaia}}
\newcommand{\gmag}{{\ensuremath{G}\xspace}}
\newcommand\gbp{\ensuremath{G_{\rm BP}}\xspace}
\newcommand\grp{\ensuremath{G_{\rm RP}}\xspace}

\begin{document} 

   \title{Gaia Data Release 4: Diffuse light imaging}
   \titlerunning{Diffuse light imaging}

 \author{D.~L.~Harrison\inst{\ref{inst1}}\orcid{0000-0001-8687-6588}
 \and H.~Cánovas\inst{\ref{inst2}}\orcid{0000-0001-7668-8022}
 \and S.~T.~Hodgkin\inst{\ref{inst1}}\orcid{0000-0002-5470-3962} 
 \and P.~W.~Burgess\inst{\ref{inst1}}\orcid{0009-0002-6668-4559}
 \and F.~De~Angeli\inst{\ref{inst1}}\orcid{0000-0003-1879-0488} 
 \and D.~W.~Evans\inst{\ref{inst1}}\orcid{0000-0002-6685-5998} 
 \and P.~J.~Osborne\inst{\ref{inst1}}\orcid{0000-0003-4482-3538} 
 \and F.~van~Leeuwen\inst{\ref{inst1}}\orcid{0000-0003-1781-4441} 
 \and N.~A.~Walton\inst{\ref{inst1}}\orcid{0000-0003-3983-8778} 
   }

\institute{
Institute of Astronomy, Madingley Road, Cambridge, CB3 0HA, UK. \email{ dlh@ast.cam.ac.uk}\label{inst1}
\and 
Telespazio UK S.L. for European Space Agency (ESA), European Space Astronomy Centre (ESAC), Camino bajo del Castillo, s/n, 28692 Villanueva de la Cañada, 28692 Madrid, Spain\label{inst2}
}

   \date{Received ; accepted }

 
  \abstract
   {\gaia{} DR4 introduces a new data product consisting of residual images derived from reconstructed and PSF-subtracted observations for approximately seven million sources. We describe the methodology used to generate this product, investigate its overall properties, and present statistical diagnostics to identify sources displaying significant extended emission. Such emission may trace scattered light from circumstellar environments, providing a powerful tool for their systematic detection and characterisation.}
   {To produce images with the sensitivity to reveal diffuse light emission in the vicinity (within 1") of \gaia{} DR4 sources for which two-dimensional observations were acquired (those brighter than $\gmag\sim 13$).
   }
   {The best-matched \gaia{} point spread function (PSF) is subtracted from every image available for each source. These PSF-subtracted images are then stacked to form the final product, a residual image and its auxiliary products (flux error, contributing window samples per pixel, and segregation mask).}
   {Visual inspection shows that many residual images contain signal that traces the scattered light emission produced by different types of circumstellar environments (including protoplanetary discs, debris discs, and evolved stars). 
   We also identify artifacts that create spurious signal, and provide with a set of statistics and metrics to allow users identifying residual images with significant scattered light emission. We provide a list of 373 visually inspected high-confidence candidates found using these statistics.
    Additionally, we show that the residual-image statistics can be used to identify nearly-resolved binaries. A classifier trained on independently orbit-confirmed systems and applied within $d<300$\,pc flags a population whose highest-ranked 5\,\% forms a distinct sequence on the colour-magnitude diagram, with orbital motion apparent in the residual image for a subset of these.
   }
   {Over seven million residual images have been produced, and are available in \gaia{} DR4. Potential use cases are presented. We show how this product may be combined with the \gaia{} DR4 astrophysical quantities to identify accreting circumstellar
   environments with significant scattered light emission. We also demonstrate how to include complementary photometric data from external catalogues, available in the \gaia{} Archive, with pre-computed cross-matches against \gaia{} data.}


   \maketitle
\section{Introduction}
\label{sec:introduction}

Circumstellar environments comprise a broad class of astrophysical structures that are intrinsically linked 
to their central stars. This heterogeneous family includes the giant envelopes around young stellar objects
(YSO's),  protoplanetary discs around pre-main sequence stars, debris discs surrounding main sequence stars,
and the dusty shells and extended envelopes that are generated by the violent mass loss episodes in evolved
stars. These environments are found around single and non-single stars spanning a wide range of masses, and
they exhibit a variety of physical properties (such as different gas to dust ratios or dust
composition) and morphologies. Being the birthplaces of planets \citep[][]{2010A&A...521L..60B, 2018A&A...617A..44K,
2019NatAs...3..749H, 2019Natur.576...61G, 2022A&A...658A..36K, 2025ApJ...990L...8V}, they are natural
laboratories to learn about (star and) planet formation and evolution \citep[see, e.g.][and references
therein]{2011ARA&A..49...67W,2020ARA&A..58..483A, 2025A&A...704A..21E,
2024MNRAS.535.1763A, 2025PASA...42..125A}.

Circumstellar environments are intrinsically fainter than the star(s) they surround at optical and near infrared
wavelengths, and imaging them has proven to be challenging in the past. However, in recent years, significant advances
in instrumentation and high contrast imaging techniques have allowed us to obtain detailed pictures of these objects
mainly from ground-based observatories, unveiling fascinating features such as warps, filaments, spiral arms, large
inner cavities, shadows, and rings \citep[e.g., ][]{2023ASPC..534..605B, 2026A&A...710A.263B, 2018ApJ...863...44A,
2023MNRAS.518.5620W, 2015A&A...578L...1C}. The small (usually micron-sized) dust particles located in the upper layers
of these environments efficiently scatter the optical and near infrared light emitted by their central star(s), which
then becomes polarised. Not surprisingly, imaging polarimetry is by far the most successful technique to image these
objects at optical and near infrared wavelengths, although interpreting these observations is not straightforward
owing to the multiple factors that contribute to polarise the light \citep[such as dust grain properties,
scattering angle, or the optical thickness, see e.g,][]{2023ApJ...953...92G, 2026A&A...710A..75R, 2015A&A...582L...7C,
2016A&A...596A..70S}. Images in total intensity are more difficult to obtain, but thanks to techniques such as Angular
Differential Imaging \citep[ADI,][]{2006ApJ...641..556M}, Reference Differential Imaging \citep[RDI,][]{2009ApJ...694L.148L},
or Spectral Differential Imaging \citep[SDI,][]{1999PASP..111..587R}, it is also possible to image these objects
\citep[noting that RDI outperforms ADI and SDI for pole-on discs, see e.g.,][]{2012A&A...545A.111M, 2019AJ....157..118R, 2022A&A...666A..32X}.

Traditionally, circumstellar environments have been first identified and characterised through the analysis of the spectral
energy distribution (SED) of the star–disc system, with spatially resolved observations obtained only through time-intensive
follow-up campaigns, primarily using ground-based facilities. More recently, dedicated large-scale imaging surveys
targeting nearby star-forming regions have significantly expanded the sample of spatially resolved protoplanetary and
debris discs at optical and near-infrared wavelengths \citep{2024A&A...685A..53G,2026A&A...709A.269G,2024A&A...685A..52G,
2024ApJ...961..245C, 2020AJ....160...24E}. As a result, the number of protoplanetary discs and debris discs imaged with
enough angular resolution to reveal their detailed morphology has grown to several hundreds. For evolved stars, this figure
is significantly lower \citep{2023A&A...671A..96M, 2025PASA...42..125A}.

In this paper we describe a new data product for the fourth data release (DR4) of the \gaia{} mission; the residual
image product. Conceptually, these images are generated following a procedure similar to RDI because an optimal Point
Spread Function (PSF) is subtracted prior to the image reconstruction. 
The spatial coverage of these residual images depends upon the available data, with a circular area with a $\sim1.3^{\prime\prime}$ radius around the central source possible. The spatial resolution (the PSF full
width at half maximum, FWHM) in the inner $0.5^{\prime\prime}$ radial region is $\sim0.1^{\prime\prime}$.
These images have been generated for all the \gaia{} DR4 observations having on-board \gmag{} band magnitude brighter than $\gmag = 13$,
with some exceptions, detailed in following Sections. This means that there are residual images for roughly
seven million \gaia{} DR4 sources distributed over the full-sky. As no other filter is applied to this sample, the
residual image product contains reconstructed, PSF-subtracted images for various types of circumstellar environments
(including protoplanetary discs, debris discs, and dusty envelopes around evolved stars) for a wide range of stellar
masses. This is - by far - the largest all-sky (magnitude limited) survey of this kind. The wealth of images included
in this product can
be used to complement the existing imaging polarimetry observations of many protoplanetary and debris discs, to discover
circumstellar environments, and/or to prepare follow up observations with different facilities.

The residual image product may also be useful for the discovery of binaries.
Close and unresolved multiple systems are relevant in the \gaia{} astrometric processing. 
An unmodelled companion distorts the single-source astrometric fit, which is exploited to flag candidate non-single stars via excess astrometric noise (RUWE; \citealt{gaia_edr3_astrometry}) or, where curvature is detectable over the mission baseline, via a formal non-single-star (NSS) orbital
solution.
Both diagnostics have blind spots: RUWE alone does not establish binarity,
and an NSS solution requires orbital curvature on timescales short enough
to be constrained within the 5.5~year duration of \gaia{} DR4; this excludes the widest
nearly-resolved pairs. However, this is a population for which a residual image, built from the same data, could show the companion directly as a spatially offset
structure.

The paper is structured as follows. Sect.~\ref{sec:pipeline} introduces the Diffuse Light Pipeline, the software used to generate this product. Sect.~\ref{sec:properties_residual_images} describes the errors, the systematics and sensitivity of the residual images. Sect.~\ref{sec:search} describes different metrics that allow us to identify residual images containing significant
(and reliable) signal.
Sect.~\ref{sec:binaries} demonstrates that this product provides another route to finding nearly-resolved binaries in \gaia{} DR4.
Sect.~\ref{sec:comp_data} shows how complementary data available in the \gaia{} Archive may be used in conjunction with the residual images. 
Finally, we conclude with a discussion in Sect.~\ref{sec:disscussion}.

\section{DiffuseLightPipe}
\label{sec:pipeline}

Residual images are produced by the Diffuse Light Pipeline (DiffuseLightPipe) which inherits a large part of its infrastructure from the Source Environment Analysis Pipeline, SEAPipe, \cite{DR4-DPACP-seapipe}.  
This includes all of the filtering applied to the input data and the criteria by which a given \gaia{} source is considered processable.
Consequently, if a \gaia{} source has not been processed by SEAPipe it will not be processed by DiffuseLightPipe.
However, this does not mean that every source processed by SEAPipe will be processed by DiffuseLightPipe, as DiffuseLightPipe has additional demands on the properties of the input data, as will be explained below.

\begin{figure}
    \centering
    \includegraphics[width=\columnwidth]{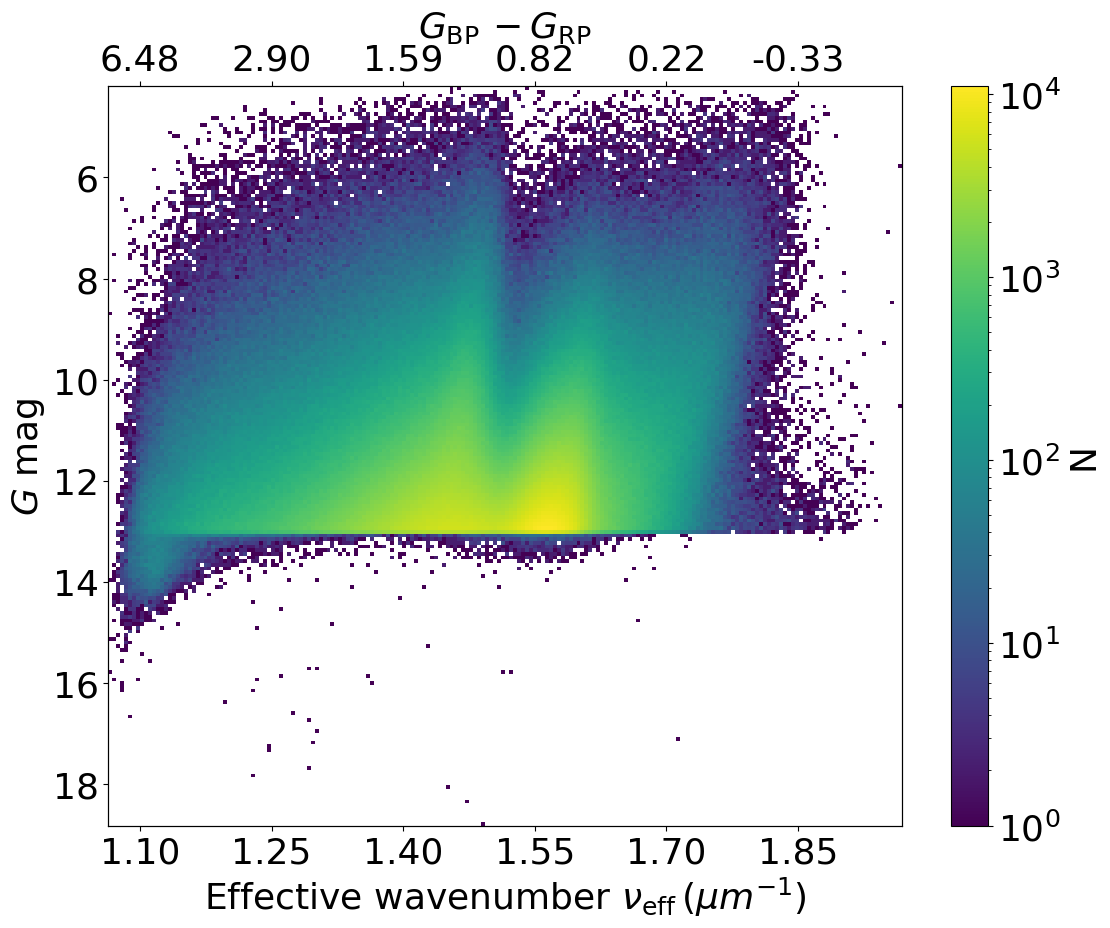}
    \includegraphics[width=\columnwidth]{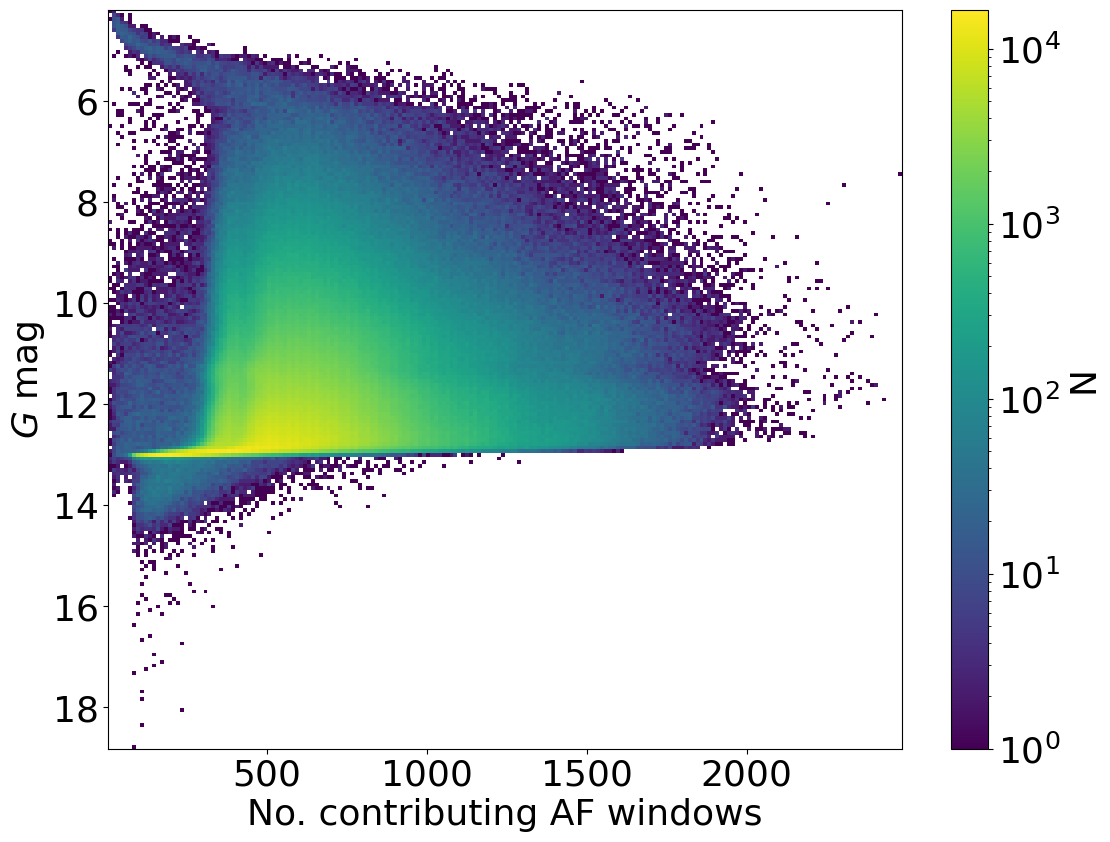}
    \caption{Top: the number of sources with residual images as a function of their \gmag-magnitude and effective wavenumber ($\nu_{\rm eff}$); the corresponding BP-RP values are approximate. 
    Bottom: the number of sources as a function of their \gmag-magnitude and the number of AF windows which contributed to their residual images.}
    \label{fig:catalogue_residual_image_properties}
\end{figure}

The characteristics of the \gaia{} scanning law \citep[][{Sect.~5.2}]{The_Gaia_mission} mean that each location on the sky has been observed
between 50 to 250 times over the 5 year nominal mission. 
The data from each of these observations, or transits, contains observations from up to nine astrometric field \citep[{AF, see Sect.~3.3.5 on}][]{The_Gaia_mission} CCDs. The data from an individual AF CCD is known as a window.
The AF window size for AFs 2 to 9 is 18 pixels in the along-scan (AL) direction and 12 pixels in the across-scan (AC) direction for sources brighter than \gmag~$\sim 13$.
An individual pixel is rectangular in shape and wider in the AC direction, this results in an on sky size for these AF windows of $\sim 1.1^{\prime\prime}$ (in AL) by $\sim 2.1^{\prime\prime}$ (in AC).
For sources fainter than \gmag~$\sim 13$ the AF windows are binned (on-board) in the AC direction resulting in one-dimensional observations.

To construct the residual images, DiffuseLightPipe uses the two-dimensional AF2-9 windows. It removes the flux of the source which triggered the observations on-board \gaia{} using the point-spread function (PSF) models described in \cite{DR4-DPACP-195}. 
The resultant PSF-subtracted AF window images are then realigned, derotated, and combined to produce the residual images.
As the windows are rectangular, with the larger dimension being the AC one, the size of these residual images is determined by AC size of the AF windows as well as how well these windows are centred on the \gaia{} source which triggered the observations. 

The colour dependencies of the PSF, in \cite{DR4-DPACP-195}, are encoded by the effective wavenumber\footnote{
This quantity is provided in the {\texttt {nu\_eff}} field included in the {\texttt {gaiadr4.all\_source\_photometry} table.}
}, $\nu_{\rm{eff}}$, hence we also use $\nu_{\rm{eff}}$ in this paper when referring to dependencies on the source colour.
The value of $\nu_{\rm{eff}}$ is computed from the low‑resolution spectra of the Blue Photometer (BP) and Red Photometer (RP), whereas the colour index, \gbp{} - \grp, is the difference between the magnitudes (or ratio of the total fluxes) measured in each photometer.
%
The colour index, therefore provides a broadband measure of the colour and while it is strongly correlated with $\nu_{\rm{eff}}$, there is no one-to-one mapping, as illustrated in \cite{gaia_edr3_astrometry}.
%
The number of sources with residual images as a function of their \gmag-magnitude and $\nu_{\rm{eff}}$ values are shown in Fig.~{\ref{fig:catalogue_residual_image_properties}}.
About 1.6\,\% of the sources in this Figure have \gmag~$>13$, and from Fig.~{\ref{fig:catalogue_residual_image_properties}} we can see that most of these sources are at the red end.
This is easily understood, once it is noted that the decision as to whether a window is binned in the AC direction happens on-board. A highly variable source is therefore likely to cross this decision threshold many times, even thought its mean magnitude is fainter than \gmag~$\sim13$.
This explanation is further confirmed by the colour-distribution of these sources, with the majority of this population likely to be Miras.
The few much fainter sources (\gmag~$\gtrsim15$), are likely to be due to sources which randomly were assigned enough calibration faint star windows (two-dimensional windows) to trigger their processing.

Given the \gaia{} scanning-law, the number of AF window observations available varies strongly with the sky location. The average number of AF windows used per source in DR4 by DiffuseLightPipe is 630, but this is highly variable as shown in the bottom panel of Fig~\ref{fig:catalogue_residual_image_properties}. 
Here we also see that those sources with \gmag~$>13$ the number of contributing AF windows reduces as the sources become fainter, which is consistent with the variable source and calibration faint star explanations above.
A low number of contributing AF windows for sources brighter than \gmag~$\sim13$, could again be due to variability or due to a larger proportion of the available AF windows being rejected at the filtering stage.

As described above DiffuseLightPipe makes use of the pre-existing SEAPipe infrastructure and code.
It is not possible to use the SEAPipe code directly to reveal diffuse light emission due to its different priorities and hence compromises made.
Adjustments and additional code were required and hence these gave rise to DiffuseLightPipe.
It is therefore useful to briefly introduce the SEAPipe package, below in Sect.~\ref{sec:seapipe}, for reference, and then detail the key differences of DiffuseLightPipe, in Sect.~\ref{sec:key_diffences}.

\begin{table*}[t]
\centering
\small
\caption{Key differences between SEAPipe and DiffuseLightPipe.}
\begin{tabular}{p{0.19\textwidth} p{0.35\textwidth} p{0.35\textwidth}}
\hline\hline
\textbf{Feature} & \textbf{SEAPipe} & \textbf{DiffuseLightPipe} \\
\hline \noalign{\smallskip}
Primary goal &
Detection of point source companions and the correction of the astrometric and photometric parameters of the primary source &
Detection of diffuse emission \\
\noalign{\smallskip}
Input data &
1D and 2D window data (also includes SM data); designed to process all sources with sufficient data &
Limited to sources processed by SEAPipe in DR4 with sufficient 2D AF windows ($\gmag \lesssim 13$) and found to be isolated point sources\\
\noalign{\smallskip}
Image processing &
Faststack and an exponential weighting scheme to suppress flux from primary in image outskirts &
Drizzle-like image reconstruction, with inverse-variance weighting and outlier rejection \\
\noalign{\smallskip}
Central-source subtraction & Not performed in DR4 & Source $\nu_{\rm{eff}}$ together with its position and flux as fit to each transit used with the PSF model to produce source-subtracted window data \\
\noalign{\smallskip}
Image segregation &
Finds point sources present &
Modified to find extended emission \\
\noalign{\smallskip}
Astrometric parameters &
Evaluated for all source present &
No analysis performed \\
\noalign{\smallskip}
\hline
\end{tabular}
\label{tab:difference_summary}
\end{table*}

\subsection{SEAPipe overview}
\label{sec:seapipe}

SEAPipe is a package that produces images around \gaia{} sources and investigates them for companions. 
Indeed, it was the sensitivity of the image subtraction version of SEAPipe, described in \cite{seapipe_methods}, which subtracts the central source to improve the discovery of faint companions, which inspired the initial investigations into whether imaging diffuse light with \gaia{} was actually possible.
The purpose of SEAPipe is to discover undetected companions which may otherwise bias the observations of the central (primary) sources.
Once any additional (secondary) sources in the vicinity are detected, SEAPipe evaluates the astrometric and photometric parameters of all sources present; supplying corrections to these parameters for the primary source.
Hence, the aim with SEAPipe is to run on all sources where possible. 
It therefore has to be efficient and for sources fainter than \gmag~$\sim13$, it has to cope with one dimensional data. 
To this end, SEAPipe uses the image reconstruction algorithm described in \cite{harrison11}. This was designed to suppress the flux of the central (primary) source in the outskirts of the image; without this suppression the flux from the long rectangular pixels of the one-dimensional data elevates the background level, and hence reduces the detectability of any companion sources.
However, this weighting scheme does not preserve flux in the resultant images.
This is not important for SEAPipe, since we are only interested in discovering the presence and positions of any companions in the images.
This step is performed by an image segregation algorithm which finds point sources in the image and returns their positions as well as rough estimates for their fluxes.
These values are then used as starting point in an image parameter analysis which uses the window data directly.
This provides astrometric and photometric parameters for the primary and for the newly discovered companions.

In the image subtraction version of SEAPipe, we are only concerned with removing the majority, but not all, of the flux of the primary source to improve the detectability of any companions. We want to prevent over-subtraction as the weighting scheme in the image reconstruction step breaks down if there are too many negative sample values.
It is therefore sufficient, and helpful in that it reduces the computational resources required, to use the mean flux of the primary source and its window positions computed from its astrometric parameters to subtract its contribution from data.
Additionally, in order to reduce the computational resources required (and because we do not necessarily have the colour information at the time it runs), the SEAPipe analyses use a fixed colour (the median colour for the \gaia{} catalogue) for all sources. 
This is an approximation as the PSF, as described above, has chromatic dependencies.

\subsection{Key differences of DiffuseLightPipe}
\label{sec:key_diffences}
To produce images of diffuse emission, the code for both the image reconstruction and the subtraction of the flux of the primary source from the window data need to be modified.
By restricting DiffuseLightPipe to those sources which are assigned two dimensional AF windows ($\gmag \lesssim 13$) we significantly reduce the number of sources we need to process (meaning we have more computational resources available per source) and we avoid the complexity of constructing images from the one dimensional data.
The image reconstruction algorithm was modified to preserve flux; it is now essentially Drizzle \citep{Fruchter_2002}, with inverse variance weighting and outlier rejection.
Moreover, the removal of the flux of the primary source from the window data was modified to fit the flux and position of the source on every transit using the PSF model appropriate for the source colour.
This then makes no assumptions on the primary source motion and does not rely on the validity of a 5-parameter astrometric fit.
The best possible estimate of the primary source's contribution to the window data may then be removed, prior to using this window data to produce the residual image.
In order to aid in the discovery of residual images of interest, we also make use of the SEAPipe image segregation step \citep{seapipe_methods}; modifying it to make it more sensitive to extended emission rather than point sources.
In SEAPipe a segment which touches two connected regions (blobs) is assigned to the background; this keeps close sources apart, while in the DiffuseLightPipe version this behaviour is changed such that these blobs will be merged into one, enabling the discovery of larger connected regions of emission.
As part of the residual image product, we deliver a pixel mask which labels the pixels belonging to the largest structure found in the image.
The key differences between SEAPipe and DiffuseLightPipe are summarised in Table~\ref{tab:difference_summary}.

\begin{figure}
    \centering
    \includegraphics[width=\columnwidth]{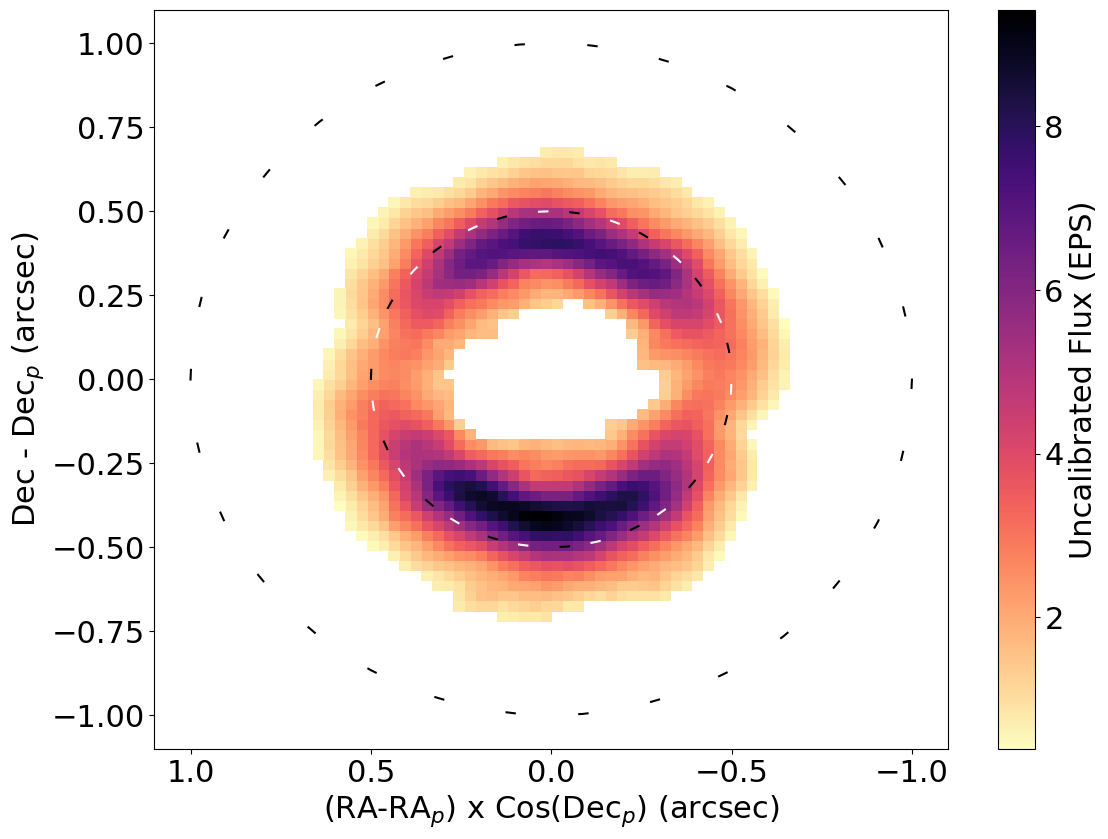}
    \includegraphics[width=\columnwidth]{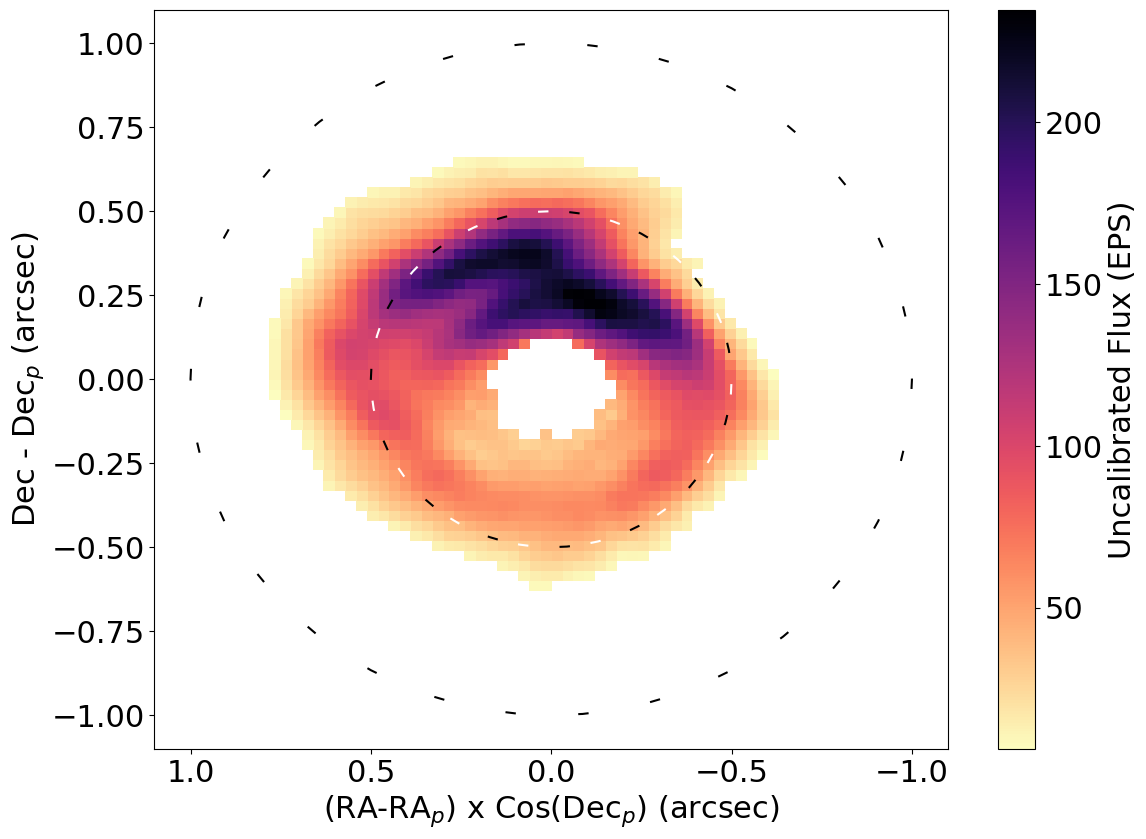}
    \caption{Top: Face-on protoplanetary disk RXJ1604.3-2130 (\gaia{}~DR4~6243393817024157184; \gmag~mag$=11.91$, $\nu_{\rm{eff}}=1.41\, \mu m^{-1}$) Bottom: Inclined ($\sim40^\circ$) protoplanetary disc HD~34700 (\gaia{}~DR4~3237512159786454272; \gmag~mag$=9.05$, $\nu_{\rm{eff}}=1.58\, \mu m^{-1}$). The black (interleaved with white) loosely dashed lines are at radii of $0.5^{\prime\prime}$ and $1^{\prime\prime}$. North is up, east is left, and only pixels with an S/N~$\geq15$ are plotted.}
    \label{fig:face-on}
\end{figure}
\begin{figure}[!htbp]
    \centering
    \includegraphics[width=\columnwidth]{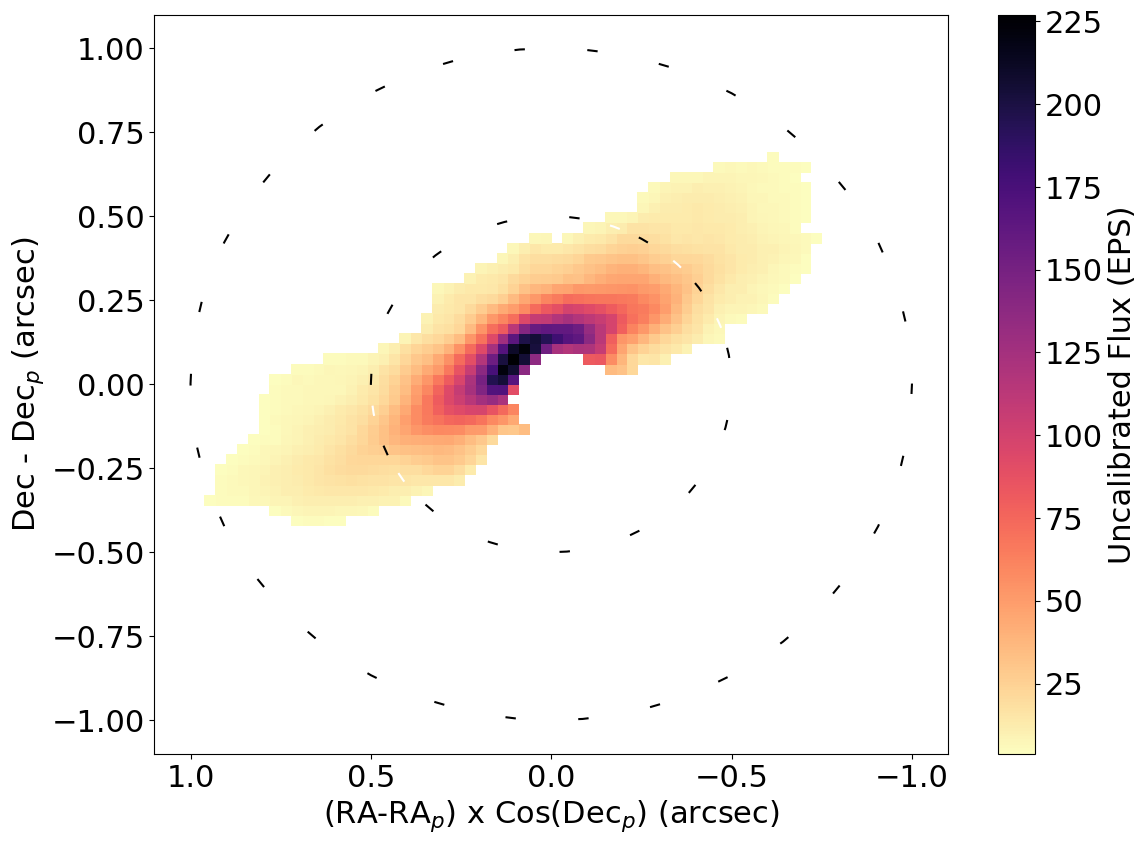}
    \includegraphics[width=\columnwidth]{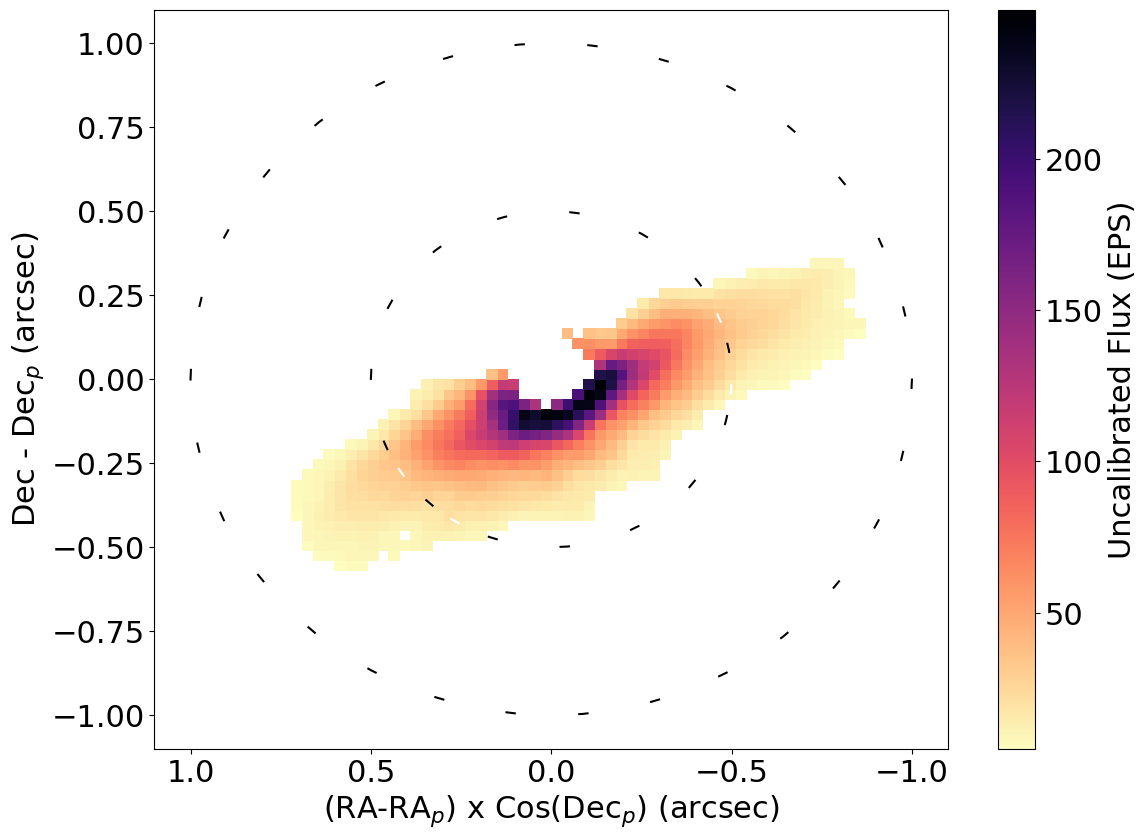}
    \includegraphics[width=\columnwidth]{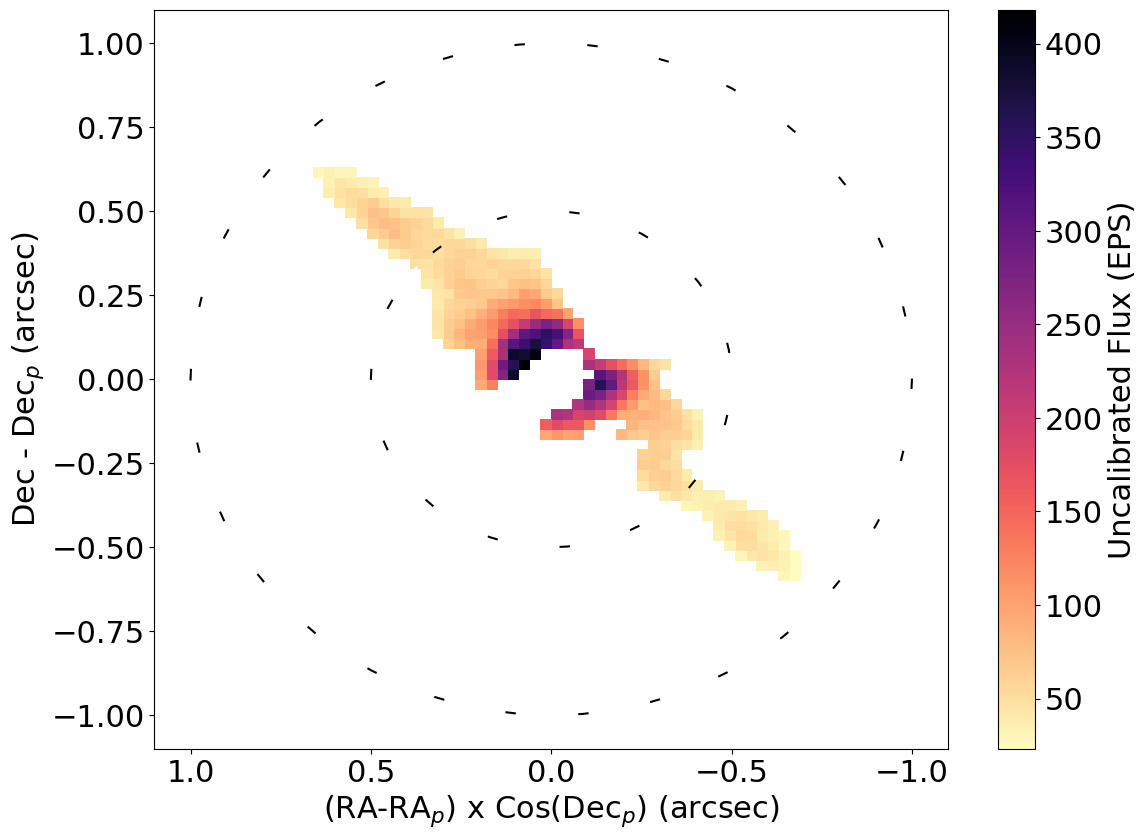}
    \caption{Edge-on debris disks, Top: HD~129590 (\gaia{}~DR4~6102199477284607872 \gmag~mag$=9.19$ $\nu_{\rm{eff}}=1.57\, \mu m^{-1}$), Middle: HD~146897 (\gaia{}~DR4~6244295760151546624 \gmag~mag$=8.99$ $\nu_{\rm{eff}}=1.59\, \mu m^{-1}$), and Bottom: HD~32297 (\gaia{}~DR4~3289902690554574464 \gmag~mag$=8.11$ $\nu_{\rm{eff}}=1.69\, \mu m^{-1}$). The black (interleaved with white) loosely dashed lines are at radii of $0.5^{\prime\prime}$ and $1^{\prime\prime}$. North is up, east is left, and only pixels with S/N~$\geq15$ are plotted.}
    \label{fig:edge-on}
\end{figure}
We now must mention one additional restriction on the sources processed by DiffuseLightPipe.
To be processed by DiffuseLightPipe a source must be found to be a companionless point source in the SEAPipe DR4 analysis.
It would not be appropriate to attempt to subtract a PSF from the window data in the cases where SEAPipe classified the primary source as extended, while the decision not to processes sources with companions is explained below and was essentially a pragmatic one.
In DR4 the vanilla version \citep{seapipe_methods} of SEAPipe was used, hence companions with large magnitude differences from their primary sources were not expected
(the sensitivity of SEAPipe to companion sources depends on their angular separation from the primary source and is described in \cite{DR4-DPACP-seapipe}).
Sources with small magnitude difference companions present a challenge for the goal of DiffuseLightPipe in that flux from the companion will obscure any any diffuse light (as was demonstrated by injecting  companions of varying magnitude differences from the primary into previously known cases of diffuse light). 
Ideally, therefore we would want to subtract the contribution of the companion(s) from the data as well.
However, the colour of any companion(s) will not necessarily be known, indeed the presence of a  companion may effect the measurement of the colour of the primary source. In other words, the presence of a companion could even impact on the successful subtraction of the primary source from the data.
Hence, it was decided these sources should not be processed by DiffuseLightPipe.
%

To demonstrate successful imaging of diffuse light we present a few selected residual images for \gaia{} sources with previously known disks. These are shown in Fig.~\ref{fig:face-on} and Fig.~\ref{fig:edge-on}. 
In Fig.~\ref{fig:face-on} we display the face-on protoplanetary disk of RXJ1604.3-2130 at the top, and the $\sim40^\circ$ inclined HD~34700 disk.
These images may be compared with those in Fig.~1 of \cite{2018ApJ...868...85P} for RXJ1604.3-2130 and Fig.~2 of \cite{HD34700} for images of HD~34700.
While Fig.~\ref{fig:edge-on} shows the edge-on debris disks HD~129590, HD~146897, and HD~32297. These images may be compared with those in Fig.~5 of \cite{2020AJ....160...24E}.


\subsection{Residual Image Data Model}
\label{sec:data model}

Each residual image is a square with 102 pixels along a side.  
The pixel coordinates are expressed as offsets in right ascension (RA) and declination (Dec) from the image centre (0,0), which is the location of the primary source to which the image belongs.
For each residual image, there are four arrays which contain the following for each image pixel:
\begin{itemize}
    \item {flux in electrons per second}
    \item {flux error in electrons per second}
    \item {the number of AF window samples which contributed to the residual image pixel}
    \item {the value of the segregation mask, with a value of 1 indicating that this pixel belongs to the largest structure found in the image.}
\end{itemize}
Additionally, the position of the primary source (the image centre) is also provided for convenience.
Sources which have residual images can found by using the \texttt{has\_residual\_image} boolean field in the \texttt{all\_source\_flags} table. This product can be only be retrieved in FITS format, and it
can be downloaded from the \gaia{} ESA Archive via the DataLink protocol.
For further information, see  \cite{2026gdr4.reptE..25H} and the \href{https://www.cosmos.esa.int/web/gaia-users/archive/help}{Archive Help Pages} (see the dedicated DataLink section) accessible from the \gaia{} ESA Archive.

\section{Properties of the residual images}
\label{sec:properties_residual_images}

In Sect.~\ref{sec:image_uncertainties} we examine both the random and systematic uncertainties in the residuals images and whether their reported errors are representative of the true errors. 
While in Sect.~\ref{sec:injection_recovery} we examine the sensitivity of these images using injection-recovery tests.

\subsection{Image Uncertainties}
\label{sec:image_uncertainties}

\begin{figure}
    \centering
    \includegraphics[width=\columnwidth]{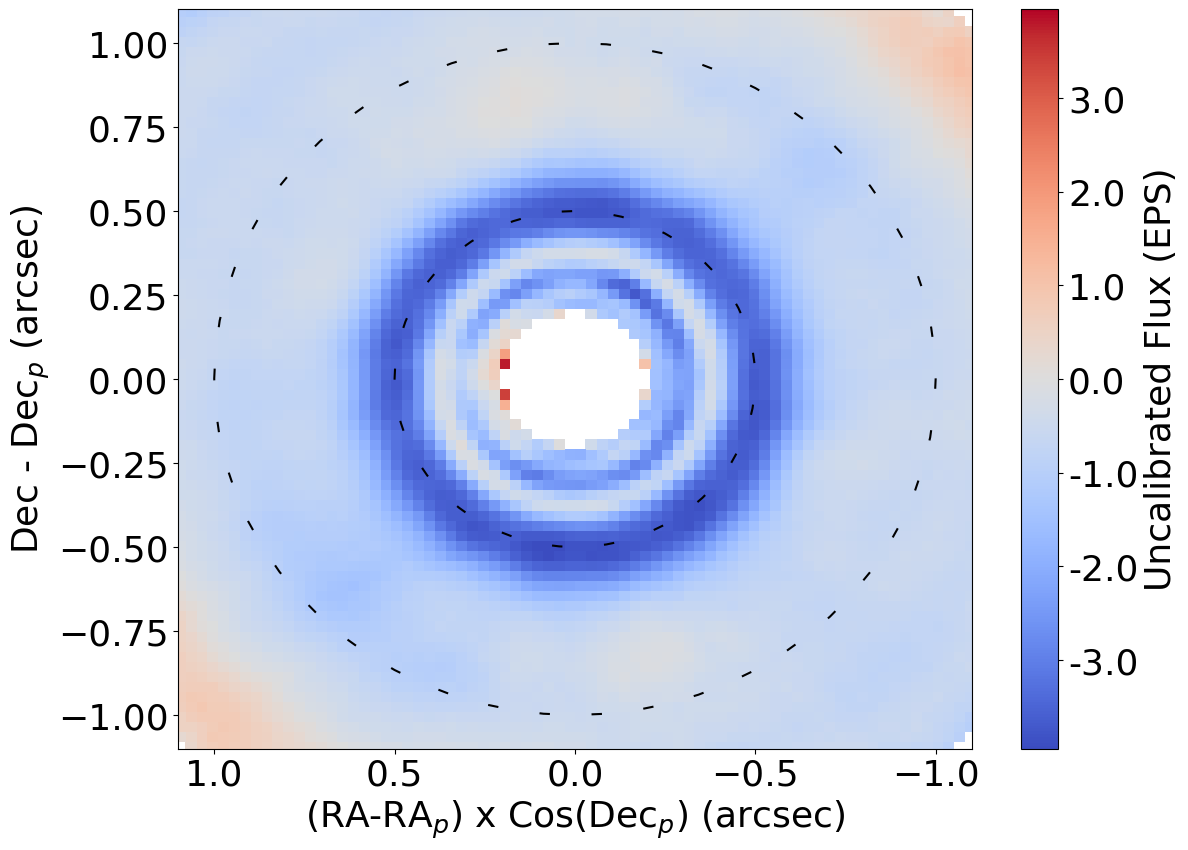}
    \includegraphics[width=\columnwidth]{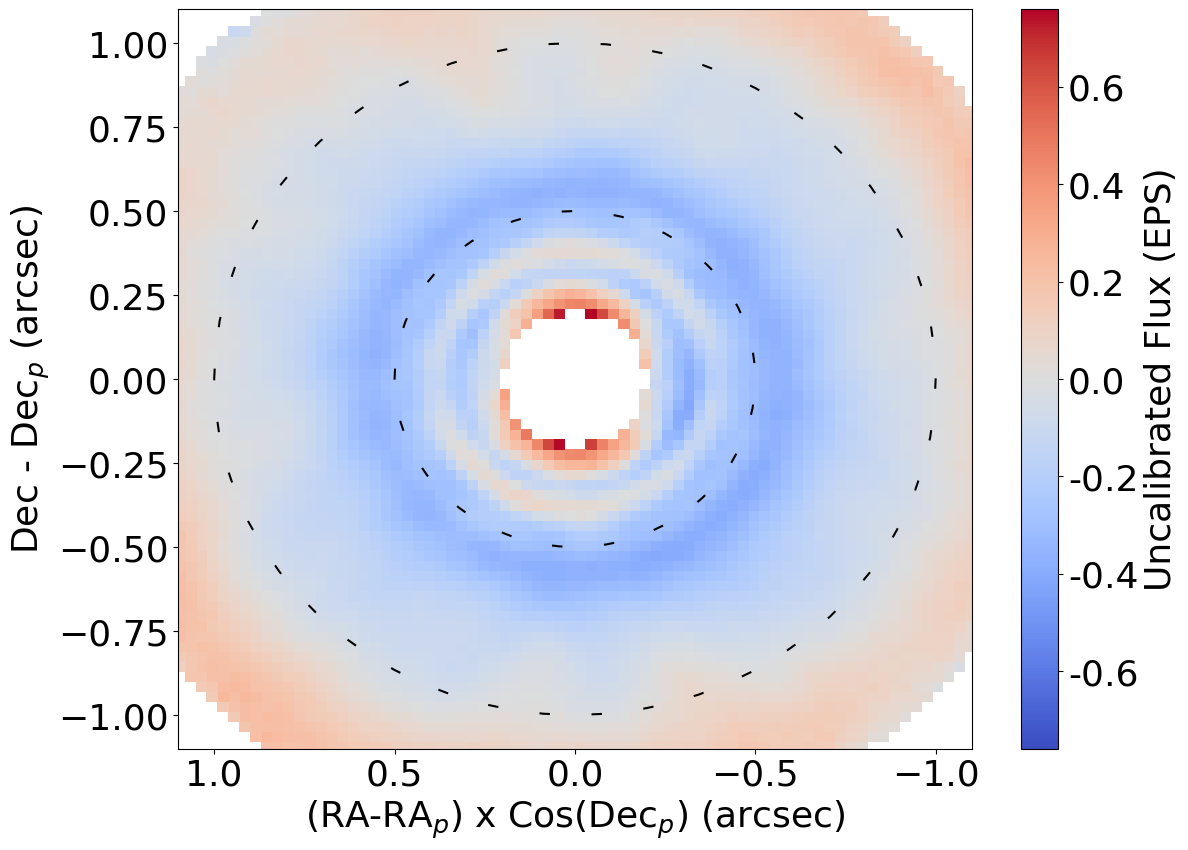}
    \caption{Median, in electrons per second (EPS), of the residual images of 1000 sources within $\pm 0.01$ magnitudes of a \gmag-magnitude of 9.5 (top) and 11.5 (bottom). Pixels inside a radius of 0.2 arcseconds are not plotted, in order to more easily visualise the ring structures further out. The diverging colour-scale is constrained such that zero is at the point of the divergence, making all blue tones negative and red tones positive. The black loosely dashed lines are at radii of $0.5^{\prime\prime}$ and $1^{\prime\prime}$.}
    \label{fig:median_residual_images}
\end{figure}
\begin{figure}
    \centering
    \includegraphics[width=\columnwidth]{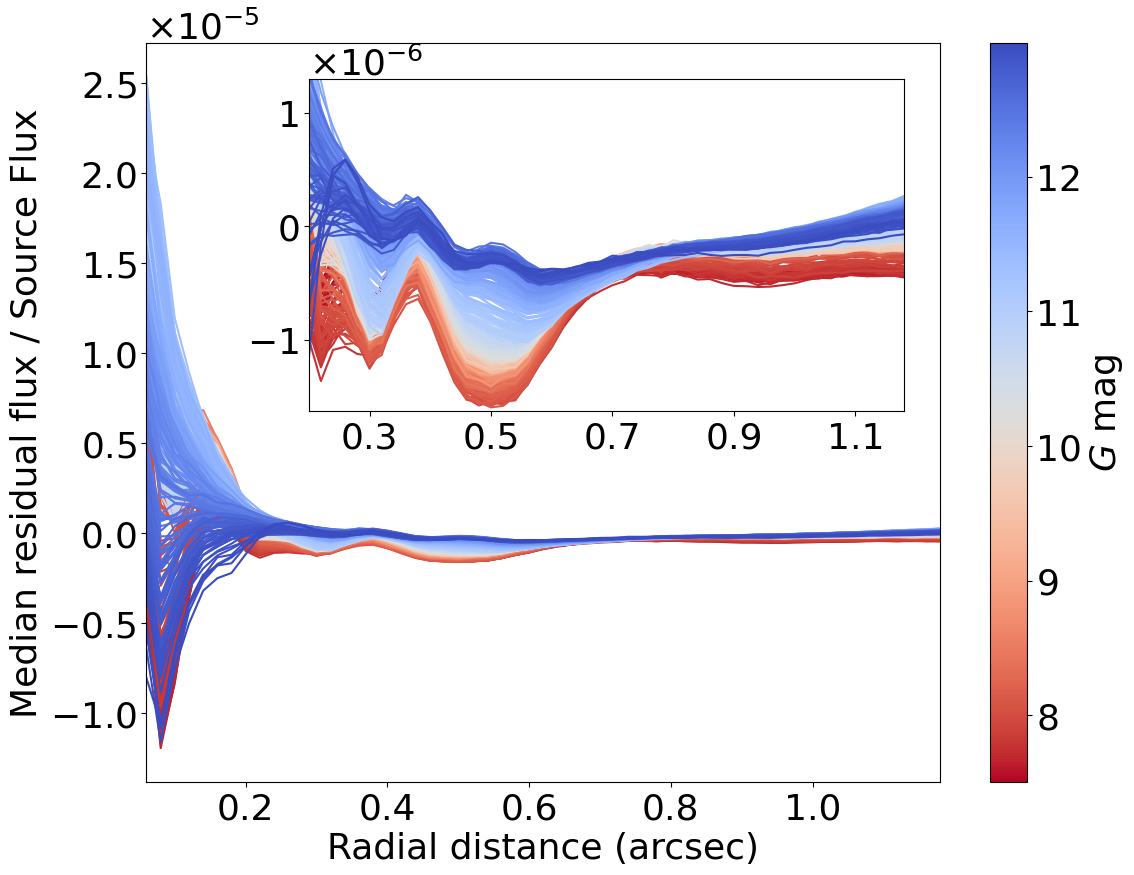}
    \includegraphics[width=\columnwidth]{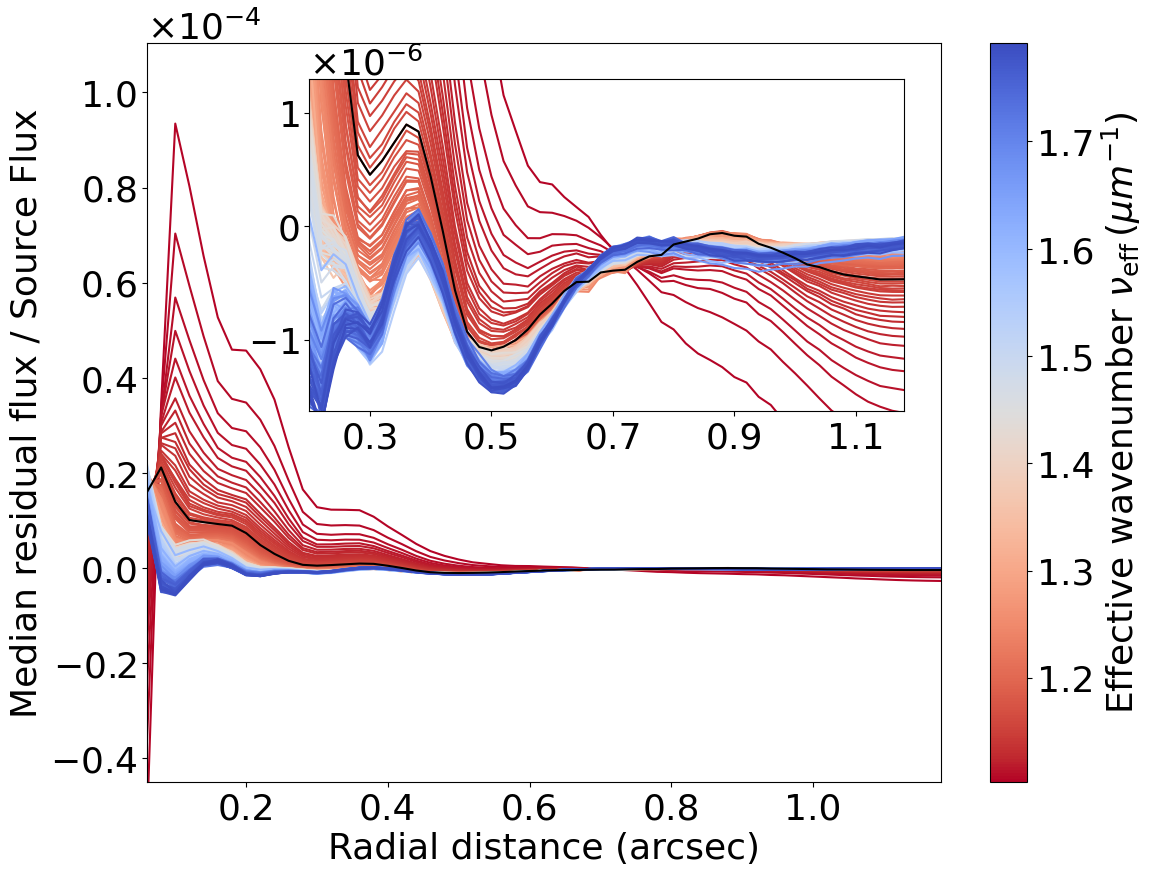}
    \caption{Top: median residuals (normalised by the flux of their primary source) with radial distance for sources in a limited colour range ($1.47\leq{\nu_{\rm{eff}}}\leq1.49\, \mu m^{-1}$), as a function of their \gmag-magnitude.
    In order to more easily visualise the residuals at larger radial distances, the insert constrains the data plotted to radial distances greater than 0.2 arcsec.
    Bottom: median residuals with radial distance for sources of \gmag-magnitude $\sim9.5$, as a function of their colour as expressed by $\nu_{\rm{eff}}$.
    The black line shows the behaviour of a source with a $\nu_{\rm{eff}}=1.24\, \mu m^{-1}$.
    Here the insert is constrained to the span the same range in both dimension as the insert in the top panel.
    }
    \label{fig:median_residuals_with_gmag_and_colour}
\end{figure}
%
As described above in Sect.~\ref{sec:data model}, all the residual images have the same coordinates relative to their \gaia{} source, as the primary source is always located in the centre of the image by construction. 
We may use this property of the images to investigate potential systematics in the residual images as well as assess the reliability of their associated errors.
To do this we assume that (a) the vast majority of residual images do not contain signatures of circumstellar environments, such that most pixels are dominated by noise, and (b) any circumstellar structures present are randomly distributed across the image plane, potential systematic residual patterns can then be investigated by computing the median value of each pixel over a large ensemble of residual images. Under these assumptions, genuine astrophysical structures are expected to average out, while persistent systematic residuals will remain visible in the resulting median image.
Fig.~\ref{fig:median_residual_images} shows two of these median residual images constructed using the residual images from \gaia{} sources within $\pm 0.01$ magnitudes of a given \gmag~magnitude; $\gmag=9.5$ and $\gmag=11.5$ in these examples.
Here we see a dependence on the radial distance from the centre of the image, with a series of positive and negative rings about the image centre. 
The ring structures are similar between the two images constructed for the different \gmag-magnitudes, but the amplitude of these concentric rings is larger in the median residual image constructed from the brighter sources ($\gmag=9.5$).
Given the dependence is just radial, we can reduce this analysis to the median residuals as a function of  radial distance.
This then allows us to more easily compare these residuals as a function of \gmag-magnitude, as shown in the top panel of Fig.~{\ref{fig:median_residuals_with_gmag_and_colour}.
Here, however, the median residual flux is normalised by the total source flux (corresponding to its \gmag-magnitude) of the subtracted primary source.
This reveals that the residuals as a proportion of the flux subtracted evolves slowly with \gmag-magnitude, with the amplitude of the ring structures diminishing at fainter magnitudes.
Additionally, to isolate the effect of any colour dependences we restrict the sources entering into the analysis to a limited colour range $1.47\leq{\nu_{\rm{eff}}}\leq1.49\, \mu m^{-1}$).
This colour range contains $\sim 6.5$~\,\% of the sources in the residual image catalogue, and it targets one of the peaks in the number density of sources as a function of colour, as shown in Fig.~\ref{fig:catalogue_residual_image_properties}.
The effects of colour on the median residuals may be seen in bottom panel of Fig.~\ref{fig:median_residuals_with_gmag_and_colour}.
Here the residuals are seen to increase sharply towards the image centre for the red sources. 
These larger residuals for sources with extreme red colours are interpreted as arising from a lack of knowledge of the PSF model, more information is available in the online DR4 documentation \citep{2026gdr4.reptE...3C}.
%
\begin{figure}
    \centering
    \includegraphics[width=\columnwidth]{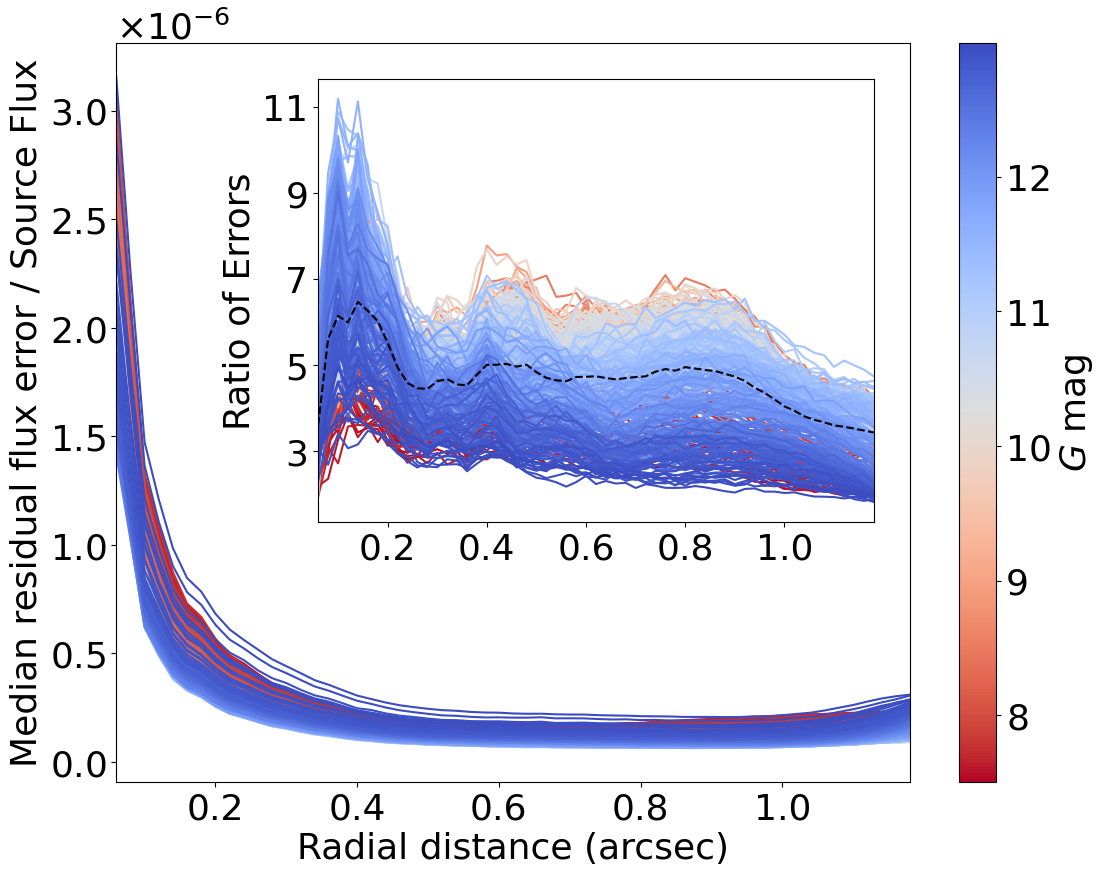}
    \caption{Median of the reported errors in the residual image fluxes (normalised by the flux of their primary source) with radial distance as a function of their \gmag-magnitude.
    The insert shows the errors evaluated from the the scatter in the median residual flux divided by this error.
    The black dashed line shows the mean value.
    }
    \label{fig:errors_with_gmag}
\end{figure}
%

We can also use this analysis to investigate whether the reported errors are over or underestimated.
Figure~\ref{fig:errors_with_gmag} shows the median residual image flux error, normalised by the source flux as a function of radial distance and \gmag-magnitude. 
This has the same functional form as the error estimated using robust statistics from the scatter in the median residual flux.
However, the errors evaluated from the scatter in the median residual flux are larger.
The insert in Fig.~\ref{fig:errors_with_gmag} shows the ratios of these errors as a function of radial distance.
The black dashed line shows the mean value of this ratio.
This implies that the flux errors provided for the residual images may be underestimated.
Hence, throughout this paper we will take a conservative approach and, unless specifically mentioned, limit ourselves to only plotting pixels in the residual images that have a reported signal-to-noise ratio (S/N) greater than 15.

\subsection{Spatial resolution and Sensitivity}
\label{sec:injection_recovery}

\begin{figure}
    \centering
    \includegraphics[width=\columnwidth]{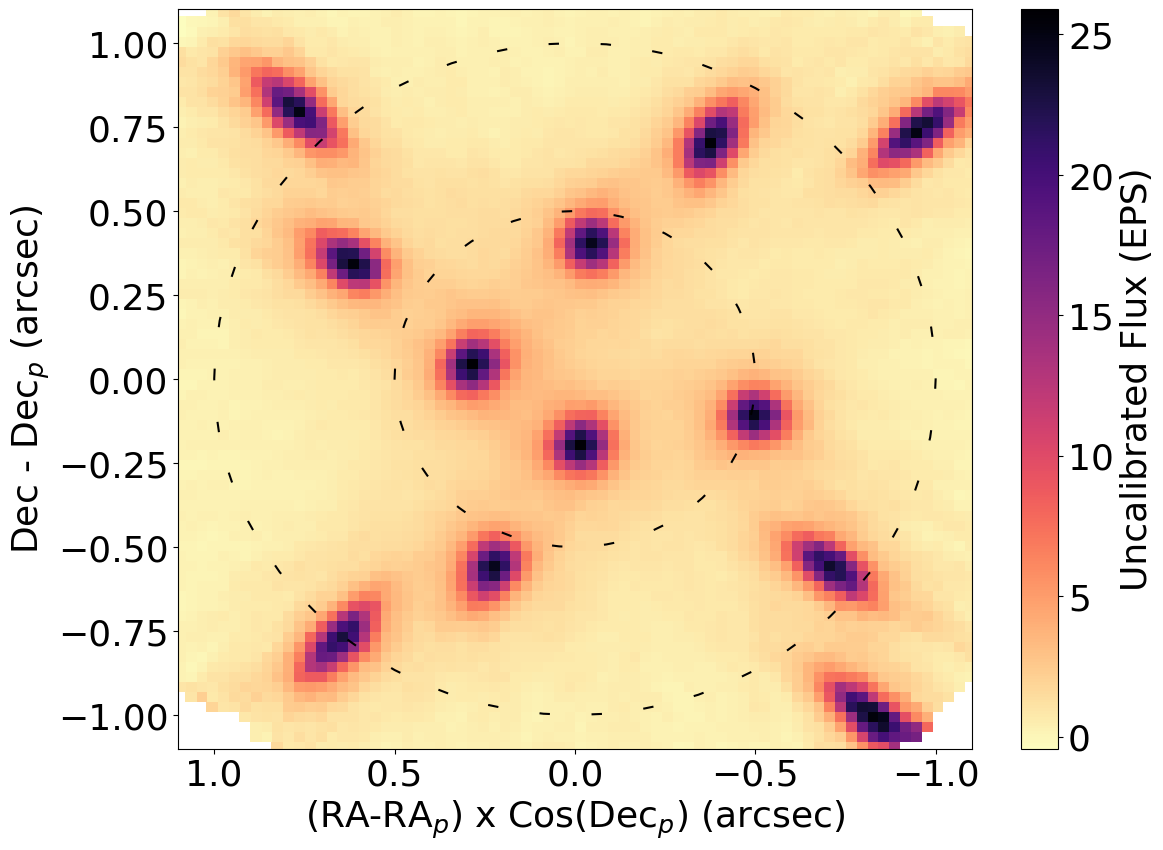}
    \caption{Pattern of point sources injected into the window data. This image was constructed from the window data which just contained the injected fluxes. All the sources have the same magnitude. The impact of the rectangular pixels and windows of \gaia\, can be seen in this image. The black loosely dashed lines are at radii of $0.5^{\prime\prime}$ and $1^{\prime\prime}$.}
    \label{fig:injection_pattern}
\end{figure}
\begin{figure}
    \centering
    \includegraphics[width=\columnwidth]{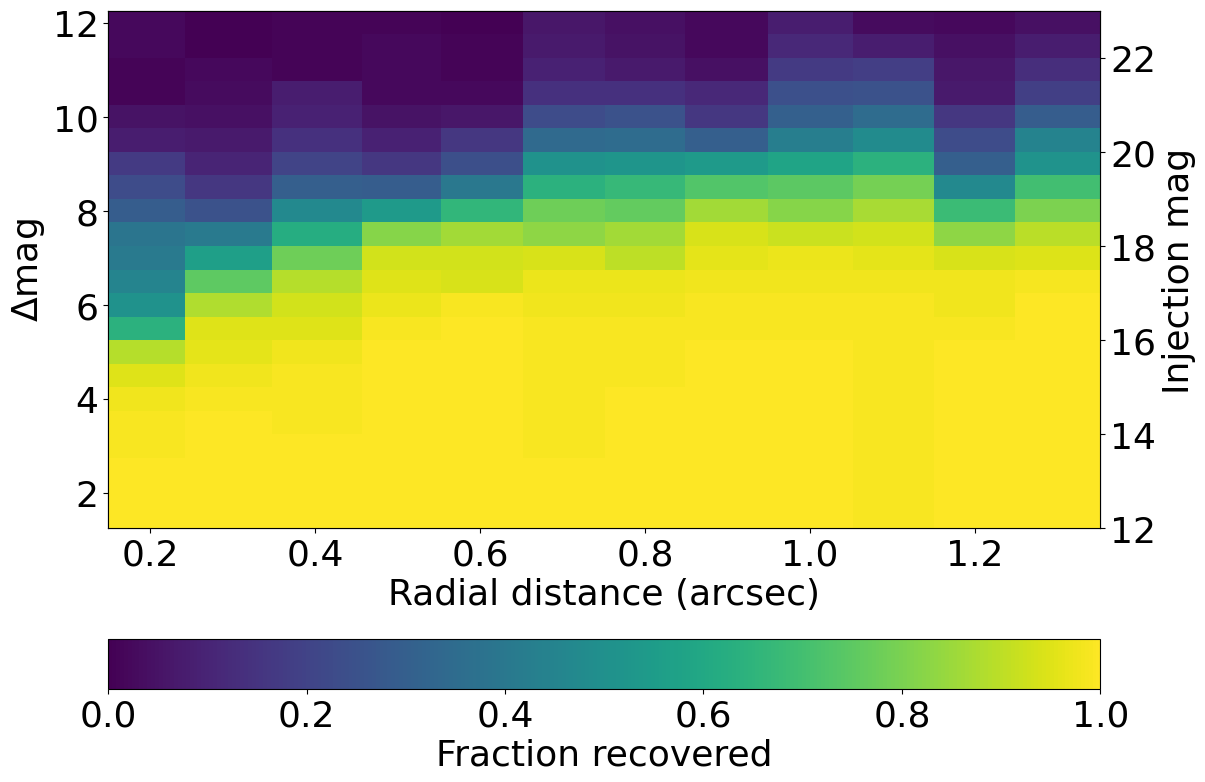}
    \caption{The fraction of sources within 10\,\% of their injected fluxes in the residual image, around primary sources of \gmag-magnitude\,$\simeq 10.75$.}
    \label{fig:injection_recovery_fraction}
\end{figure}
\begin{figure}
    \centering
    \includegraphics[width=\columnwidth]{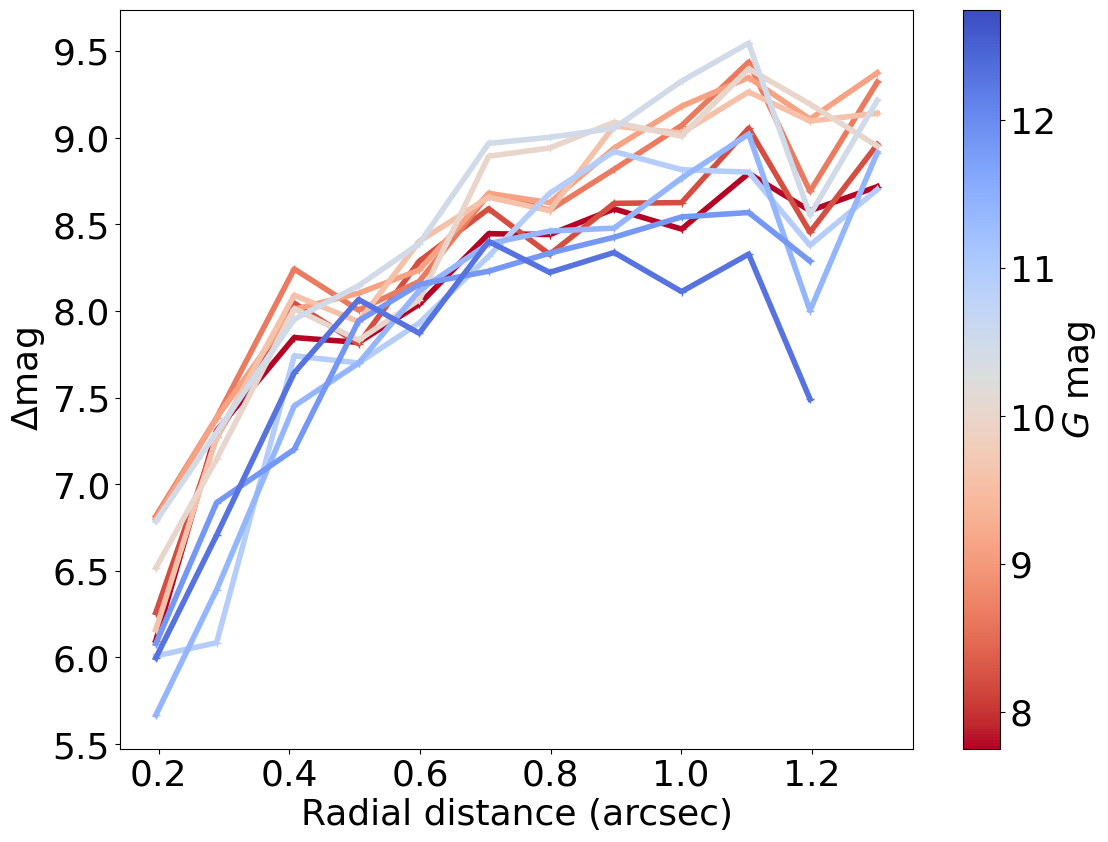}
    \caption{The magnitude difference at which there is a 50\,\% chance of a successful recovery by our definition of the flux in the residual image being within 10\,\% of the injected flux.}
    \label{fig:injection_recovery_versus_primary_gmag}
\end{figure}
In order to evaluate the sensitivity of the residual images, point sources were injected, at different locations with respect to the primary source, into the window data prior to the subtraction of the primary source flux and consequent evaluation of the residual image \citep[following a similar methodology to what has been done by][among others]{2015MNRAS.454..129V, 2017A&A...598A..43C, 2018MNRAS.480...35Z, 2016A&A...587A..57Z}.
Figure~\ref{fig:injection_pattern} shows an image reconstructed from window data which just contained these injected point sources. These point sources all have the same magnitude. However, as visible in Fig.~\ref{fig:injection_pattern} not all the point sources have the same shape in the reconstructed image. This arises from the rectangular shape of the \gaia{} CCD pixels, the rectangular shape of the windows, and the scanning law.
The \gaia{} pixels are roughly three times larger in the across-scan, AC, direction than in the along-scan, AL, direction.
As previously described, for \gmag~$<13$, the AF windows are $\sim 1.1^{\prime\prime}$ in the AL direction and $\sim 2.1^{\prime\prime}$ in the AC direction.
As the scanning law means that the source is observed in many different orientations, this means that the area of the residual image is determined by the wider window dimension in combination with the on-board accuracy of centring the windows on the target (primary) source.
Also seen in Fig.~\ref{fig:injection_pattern} a point source with a radial distance from the image centre such that it always lies within the AF windows regardless of the scan angle appears circular. 
In this region the effective PSF has a FWHM~$\sim 0.1^{\prime\prime}$.
While point sources which lie further out and hence are not present in every AF window appear elongated. 
This is because the observations of these sources come from a limited range of scan orientations, so consequently they do not receive the higher resolution AL pixel information in every direction. This leaves a direction in which we see 
elongation due to the larger pixel size in the AC direction.

This pattern of spatial resolution will be present in all images. However, for sources at low ecliptic latitudes the scanning law is dominated by two orthogonal scan directions, and consequently these images may not have data in all areas of the image away from the centre.
This will be visible in the number of AF samples which contribute to the residual image pixels.

The arrangement of point sources in Fig.~\ref{fig:injection_pattern} was injected into the window data of 11 groups each containing 100 randomly selected primary sources. These groups were defined by their \gmag-magnitude, starting at 7.75 and incrementing in steps of 0.5 to span the magnitude range of the residual images.
The point sources were injected at 21 different magnitude differences from their primary source, starting with a magnitude difference of $\Delta \gmag=1.5$ and incrementing in steps of 0.5.

Figure~\ref{fig:injection_recovery_fraction} shows the results for the group of randomly selected sources with  \gmag-magnitudes\,$\simeq 10.75$. Here we see the fraction of injected point sources successfully recovered in the residual images, as a function of the magnitude difference of the injected sources from their primary source and the radial distance of the injected source from the image centre. 
A successful recovery is defined as the point source in the residual image being within 10\,\% of its flux in the image constructed from the window data which just contained the injected fluxes.
Figure~\ref{fig:injection_recovery_versus_primary_gmag} directly compares these results from primary sources with different \gmag-magnitudes. Again we show fractional recovery as a function of magnitude difference and radial distance, but a given fraction recovery of 50\,\%  is chosen to allow us to compare how this varies with the primary source magnitude.
This plot reveals that the important factor in whether a source is successfully recovered is not its magnitude, but its magnitude difference from its primary source, as well as the angular separation from this source.
The other feature of the residual images revealed in Fig.~\ref{fig:injection_recovery_versus_primary_gmag} is the absence of data for the largest radial distance from the image centre for the two faintest primary \gmag-magnitude groups.
This is due to an increase in the precision of centring the window on-board \gaia{} in these magnitude ranges, which has the effect of reducing the area of the residual image, and consequently this last test source is always outside of these images.

\section{Searching for residual images of interest}
\label{sec:search}

\begin{figure}
    \centering
    \includegraphics[width=\columnwidth]{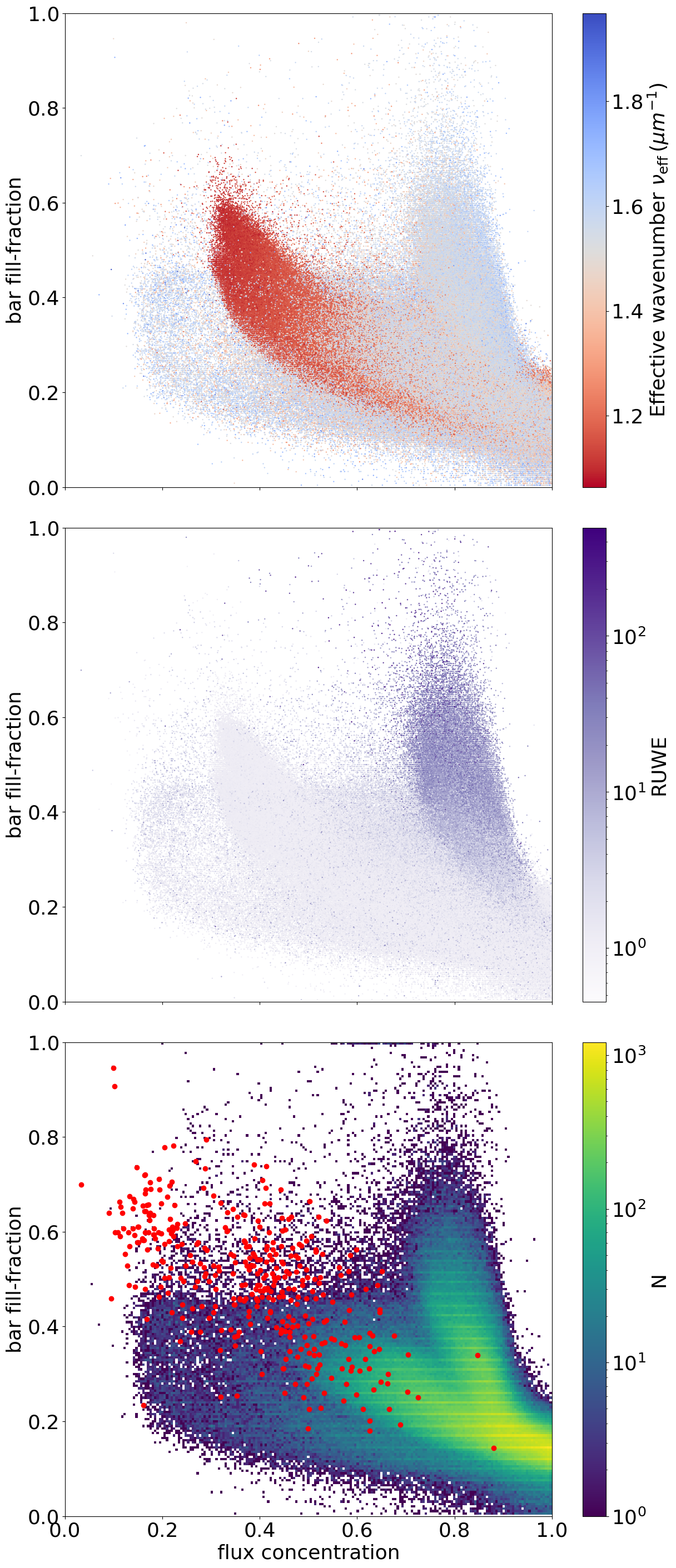}
    \caption{Top: Sources with residual images, coloured by their $\nu_{\rm eff}$ value, as a function of their computed statistics of \texttt{bar fill-fraction} and \texttt{flux concentration}.
    Middle: Sources with residual images, coloured by their RUWE value.
    Bottom: Number of sources with residual images. The data is restricted to those residual images where \texttt{flux~concentration}~$<1.0$, \texttt{bar~fill-fraction}~$>0.0$ and where sources with extreme red colours ($\nu_{\rm eff} < 1.24\, \mu m^{-1}$) have been excluded. The red circles show the locations of diffuse emission as confirmed through visual inspection.}
    \label{fig:combined_stats}
\end{figure}

\subsection{Searching for scattered light}
\label{sec:search_scattered_light}

As described in Sect.~\ref{sec:key_diffences}, to be processed by DiffuseLightPipe, and hence have a residual image, a source must be found to be a companionless point source by SEAPipe.
However, this does not mean that the residual images will not contain point sources.
Indeed for DR4 no central-source subtraction was performed, meaning that SEAPipe is likely to have missed sources particularly at small angular separations and large magnitude differences from their \gaia{} source. 
For details of the SEAPipe performance for DR4 see \cite{DR4-DPACP-seapipe}.
The residual images, therefore, will not just contain diffuse light emission, they will also contain point sources, both bound and unbound companions of the central \gaia{} source.
Here it is also important to note other considerations which should be kept in mind when interpreting these images.
When stacking the individual window data the central source is held stationary so anything which moves with respect to it will not necessarily be imaged clearly.
For example the orbit of a companion could be visible in the residual image as an arc (bound companion), or a line (unbound companion).

A visual inspection of residual images with a high significance residual signal is not therefore an efficient method of finding cases of diffuse light emission.
This difficulty was the reasoning behind the addition of a segregation mask to the residual image product. This mask delineates the largest contiguous region of emission in the image.
The mask and the image data can be used to compute statistics which will make it easier to find candidate diffuse light images.
Various statistics were evaluated and used with a dimension reduction technique known as Uniform Manifold Approximation and Projection (UMAP) \cite{mcinnes2020umapuniformmanifoldapproximation}. 
This technique allows us to see how data clusters, the hope being that if we have chosen meaningful statistics the images containing scattered light should cluster together. 
By seeing where the known cases are we can therefore select which residual images should be visually inspected to confirm or reject their inclusion in a list of candidates.
The starting point for these known cases was the small sample of residual images revealed to have scattered light in the initial investigations (used to demonstrate that this was actually possible with \gaia{} data), which targeted only known or suspected (via infrared excess) cases of scattered light. 
This was an iterative process, as our understanding of the data improved we were able to select statistics which produced better clustering results.
It soon became apparent that in order to avoid a prohibitive amount of visual inspections, it would be necessary to filter out sources with extreme red colours.
The exact value of this colour-cut is therefore somewhat arbitrary, but we chose to filter out the 201,276 sources with $\nu_{\rm eff} < 1.24\, \mu m^{-1}$.
This is 2.86\,\% of full residual image dataset.
The statistics which proved the most useful for diffuse light emission discovery are described below.  

\texttt{Bar fill-fraction}: This aims to provide a measure of the size of the extended emission which does not discriminate against edge-on disks. The pixels which lie in a bar $0.1^{\prime\prime}$ high and $2.2^{\prime\prime}$ wide centred on the image centre are used to evaluate a fill-fraction statistic. The fill-fraction is the number of pixels (in the bar) which are in the mask and have an S/N>15 divided by the number of pixels with observations (in the bar). The bar is then rotated, with 32 rotations required to cover the full image, and this statistic is computed on each rotation. The \texttt{bar fill-fraction} statistic is then the maximum value of the fill-fraction from these 32 evaluations.  The number of rotations is set so that each pixel within a radius of $1^{\prime\prime}$ is present in a least one bar.

\texttt{Flux concentration}: This aims to provide a measure of how concentrated the flux is, is most of the flux coming from a small area or is it more spread out. This uses the image pixels which are in the segregation mask and have S/N>15. 
The total summed flux of these pixels is evaluated, as well as the sum of the 96 highest flux-valued pixels.
The \texttt{flux concentration} is the ratio of these values. If there are 96 or less image pixels which meet the selection criteria the \texttt{flux concentration} will have a value of 1.
The choice of 96 pixels means that a typical point source should return a \texttt{flux concentration} of 1.

\texttt{Mask fraction}: the number of pixels in the segregation mask with an S/N>15 divided by the number of observed pixels in the residual image.

\texttt{Mask significant fraction}: the number of pixels in the segregation mask with an S/N>15 divided by total number of pixels in the image with an S/N>15.

\texttt{Max\_flux\_radial\_dist}: the image is divided into radial bins of 50~mas in width, and in each bin the total flux corresponding to pixels with S/N>15 is evaluated. This parameter is the maximum value found.

\texttt{Max\_flux\_radial\_dist\_ratio}: in the radial bin which corresponds to the maximum flux value of \texttt{max\_flux\_radial\_dist}; the number of pixels with S/N>15 is divided by the total number of pixels in the radial bin.

Fig.~\ref{fig:combined_stats} shows the distribution of residual images as a function of the first two of these statistics, \texttt{flux~concentration} and \texttt{bar~fill-fraction}.
The top and middle panels colour-code the data by their associated $\nu_{\rm eff}$ and RUWE (Renormalized Unit Weight Error) values.
Here we see that the red sources cluster together, dominating the lower branch in the plot.
This is due to the larger level of systematic residuals in the images for these very red sources, as was shown in Sect.~\ref{sec:properties_residual_images}.
The upper branch is dominated by sources with high values of RUWE, which is a measure of how well the astrometric solution for the star fits a single-star model.
High values of RUWE could indicate binarity, it is therefore possible that this branch represents binaries that are close to being resolved (see Sect.~\ref{sec:binaries}).
Finally, the bottom panel shows the number density of sources with residual images as a function of \texttt{flux~concentration} and \texttt{bar~fill-fraction}, first restricting the data to those residual images where \texttt{flux~concentration}~$<1.0$ and \texttt{bar~fill-fraction}~$>0.0$ (13.67\,\% of the sources with residual images) and then removing sources with extreme red colours.
The data is now restricted to sources with $\nu_{\rm eff} \geq 1.24\, \mu m^{-1}$, \texttt{flux~concentration}~$<1.0$, and \texttt{bar~fill-fraction}~$>0.0$. This represents 11.92\,\% of the sources with residual images.
Additionally, we show the locations of cases of diffuse emission as confirmed through visual inspection.
At this point we note that 17 of these visually inspected candidates, discovered before our imposed colour-cut, have $\nu_{\rm eff} < 1.24\, \mu m^{-1}$.
This again underscores the arbitrary nature of any colour-cut. We demonstrated in Sect.~\ref{sec:image_uncertainties} the level of systematic residuals increases as $\nu_{\rm eff}$ decreases.
This leads to diminishing returns in terms of the number of objects with signal above any systematic residuals. We note that all 17 have $\nu_{\rm eff} \geq 1.20\, \mu m^{-1}$.

\subsection{Systematics found}
\label{sec:systematic_images}
\begin{figure}
    \centering
    \includegraphics[width=\columnwidth]{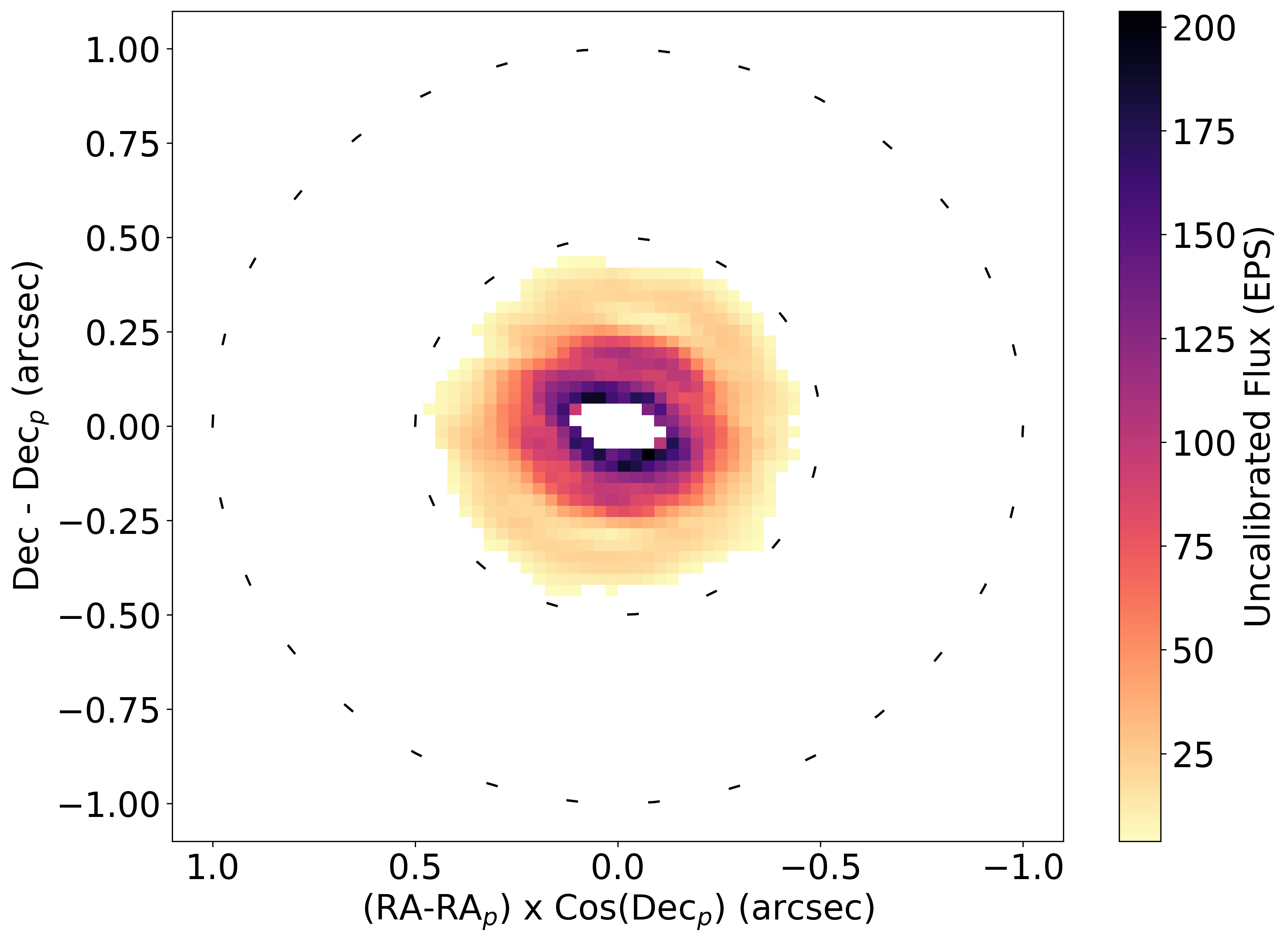}
    \caption{An example of the visual appearance of the systematic residuals for an extreme red source, for this particular source $\nu_{\rm eff} = 1.15\, \mu m^{-1}$ } %
    \label{fig:extreme_red_systematic}
\end{figure}
\begin{figure}
    \centering
    \includegraphics[width=\columnwidth]{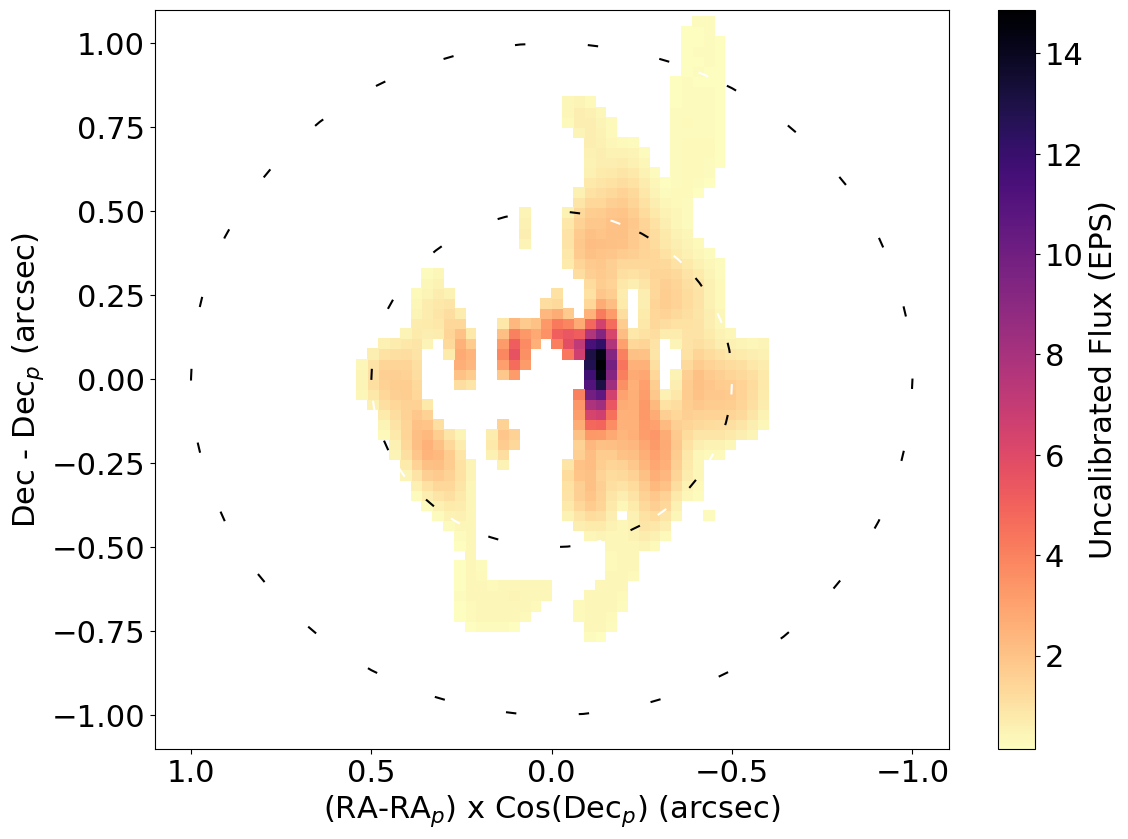}
    \includegraphics[width=\columnwidth]{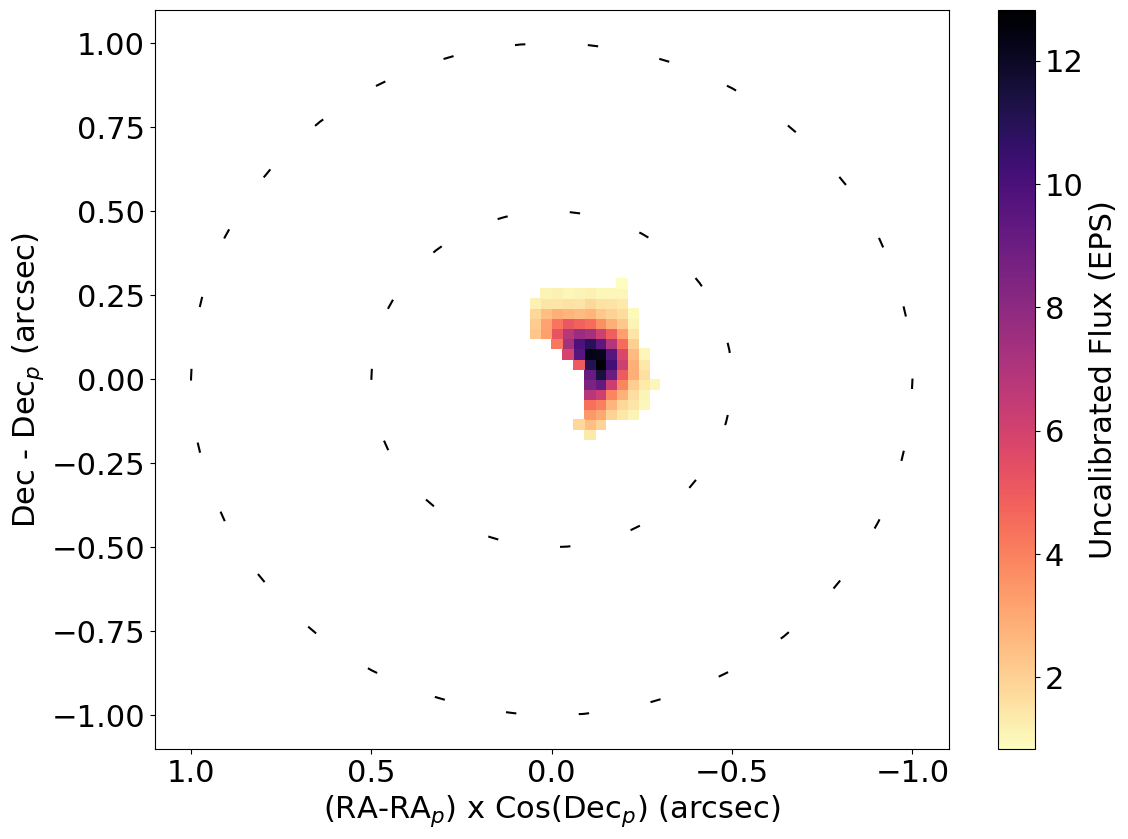}
    \caption{Top: an example of a residual image suffering from the positional dependent systematic. Bottom: the residual image for the same source produced after excluding data from before OBMT revolution 1330.} %
    \label{fig:epsl_systematic}
\end{figure}
\begin{figure}
    \centering
    \includegraphics[width=\columnwidth]{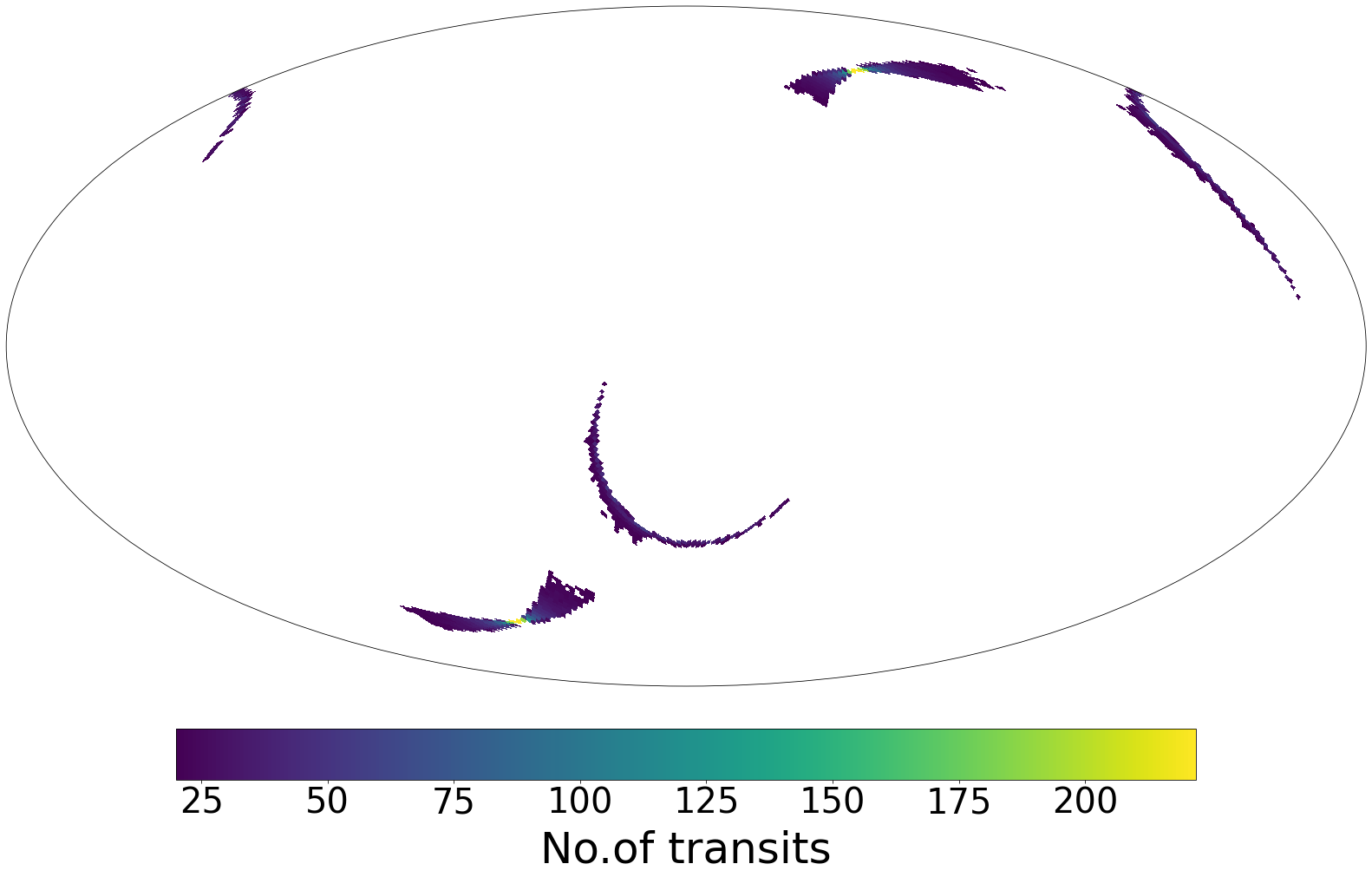}
    \caption{The sky locations, in equatorial coordinates, which have more than 20 transits before OBMT revolution 1330.}
    \label{fig:early_mission_coverage}
\end{figure}
Our analysis described in Sect.~\ref{sec:image_uncertainties} is only sensitive to global systematic effects, dependent either on the source colour or \gmag-magnitude.
We found that extremely red sources had on average large levels of residuals in their images.
An example of the visual appearance of these residuals is shown in Fig.~\ref{fig:extreme_red_systematic}.
This is why, as explained previously extremely red sources were excluded.
More localised systematic effects were discovered in the visual inspection of candidates found via UMAP projections.
Images which contained suspiciously similar structures, belonging to sources in close proximity to one another on the sky were found. An example of one of the higher S/N cases is shown in the top panel of Fig.~\ref{fig:epsl_systematic}. This source is located close to the north ecliptic pole.
These suspicious images are seen in very specific locations on the sky, and these correspond to locations which were observed many times early in the mission.
The performance of the PSF models are known to be degraded before OBMT (on-board mission time) revolution 1330, and the suspicious image locations correspond directly to where there are 20 or more transits from this period, with high S/N cases only occurring near the ecliptic poles. 
Figure~\ref{fig:early_mission_coverage} shows these locations in equatorial coordinates, the large number of transits at the ecliptic poles is due to the ecliptic pole scanning law (EPSL) which was used at the beginning of the mission.

To confirm that these suspicious structures are indeed due to a degraded PSF model, a few affected sources were reprocessed to exclude the early mission data.
The bottom panel of Fig.~\ref{fig:epsl_systematic} shows the residual image for the same source with (top) and without (bottom) the transits from the period of degraded PSF models.
The image without the inclusion of the degraded period, clearly reveals a faint companion with no extended structures present.
This confirmed that these suspicious structures are indeed systematic residuals due to the PSF model used to subtract the central source from the data.
It is possible to check if a given source has been observed more than 20 times before OBMT revolution 1330 (equivalent to 2014-09-26T08:14:47.420725562 at Barycentric Coordinate Time, TCB, as this information can be readily obtained from the Gaia Observation Forecast Tool - GOST\footnote{\url{https://gaia.esac.esa.int/gost/}}.

\section{Binaries}
\label{sec:binaries}

The branch of enhanced RUWE in the \texttt{flux~concentration} -- \texttt{bar-fill-fraction} plane (Fig.~\ref{fig:combined_stats}) suggested that some sources with a residual image were nearly-resolved binaries: companions close enough to perturb the single-source astrometric and photometric solution, but not resolved into two \gaia{} sources. We tested this by training a classifier to separate orbit-confirmed binaries from astrometrically single stars using the residual-image statistics alone.
Apart from restricting the data to the selection where $\nu_{\rm eff} \geq 1.24\, \mu m^{-1}$, \texttt{flux~concentration}~$<1.0$, and \texttt{bar~fill-fraction}~$>0.0$ described in
Sect.~\ref{sec:search_scattered_light}, we imposed no further selection on any residual-image statistic at any stage, and trained and applied the classifier to the full sample. 
Our aim was to demonstrate the binary content of the
residual images, not to present a candidate catalogue. We measured the
statistics from the published residual image data and drew both label sets (i.e. 'binary' or 'single') from public catalogues, so the analysis can be reproduced independently of the model
trained here.

We took positive labels from the Washington Double Star (WDS) Sixth Catalog
of Orbits of Visual Binary Stars \citep{hartkopf2001}, which lists Keplerian
elements for 4,051 visual binaries. WDS positions are epoch J2000.0, so we propagated each
\gaia{} position back to J2000.0 using its DR4 proper motion before matching;
the 17.5 yr baseline to the DR4 reference epoch (2017.5) is not negligible at
these separations. Within $3^{\prime\prime}$, a radius at which the expected
number of chance alignments across the catalogue is $\ll1$, 1,552 WDS systems matched a source in our sample of 838,713.

We retained systems with a well-determined orbit (grades 1--4 and 8), a predicted separation at 2017.5 of $0.03$--$0.3^{\prime\prime}$, comparable to
the angular resolution of the residual images, and a period exceeding 10~yr,
approximately twice the nominal 5.5~yr \gaia{} baseline (2014.6--2020.1), so
that at most half an orbit was traced and orbital motion did not appreciably
smear the stacked image. This left 664 systems, with median period 46~yr,
interquartile range 22--112~yr, and a tail extending to several thousand
years.

At the longer periods \gaia{}'s non-single-star (NSS) processing, which requires
detectable curvature in the astrometric or radial-velocity time series over
the mission baseline, will not constrain an orbital solution. Indeed, only 75 of the
664 systems (11.3\,\%) had a DR3 or DR4 non-single-star solution in any
channel: DR3 two-body orbits; DR4 two-body orbits, resolved
pairs and multiple-orbit solutions; DR4 acceleration solutions; and DR4
non-linear and RV-trend spectroscopic solutions. The residual images
therefore reached a population of nearly-resolved binaries largely inaccessible
to \gaia{}'s own multiplicity pipelines (NSS). Some overlap between the two is
expected at the short-period end of our selection, and we retained these 75
rather than discard the best-confirmed labels available; they are
morphologically distinct, with more compact residuals (median bar
fill-fraction 0.28 against 0.40, mask fraction 0.044 against 0.080) and
shorter periods, as expected for the pairs NSS can characterise.

We drew negative labels from a single-star reference sample, selected from the
same 838,713 sources by requiring RUWE $<1.2$;
\texttt{ipd\_frac\_multi\_peak}~$=0$;
\texttt{ipd\_gof\_harmonic\_amplitude}~$<0.5$; no DR3 NSS, DR4
acceleration or SBX (successor to SB9; \citealt{pourbaix2004};
\citealt{merle2026}) solution; and a DR3--DR4 proper-motion anomaly
$|\Delta\mu| < 0.3\,\mathrm{mas\,yr^{-1}}$. These criteria were astrometric
and catalogue-based only; no residual-image statistic entered, so both label
sets were independent of the classifier features. This left 182,523 sources.

We restricted labels and classification to $d<300$\,pc (parallax-based,
$\varpi/\sigma_\varpi>5$), the volume containing 91\,\% of the orbit-confirmed
binaries and within which parallaxes support the colour-magnitude test below.
This gave 604 positive and 17,756 negative labels, and 117,050 sources to
classify. We trained a random forest \citep{breiman2001randomforests,
pedregosa2011scikitlearn} on \texttt{flux~concentration}, \texttt{bar fill-fraction},
\texttt{max\_flux\_radial\_dist\_ratio}, \texttt{mask fraction}, \texttt{mask significant fraction}, \texttt{max\_flux\_radial\_dist}, and a recomputed DR4 equivalent of
the \textit{Gaia} DR3 BP/RP photometric flux excess factor. The orbit-confirmed binaries occupied the high-RUWE branch of the
\texttt{flux-concentration} -- \texttt{bar-fill-fraction plane} (Fig.~\ref{fig:binaries_method}), and tended towards higher values of \texttt{max\_flux\_radial\_dist\_ratio}.

\begin{figure}
  \centering
  \includegraphics[width=\columnwidth]{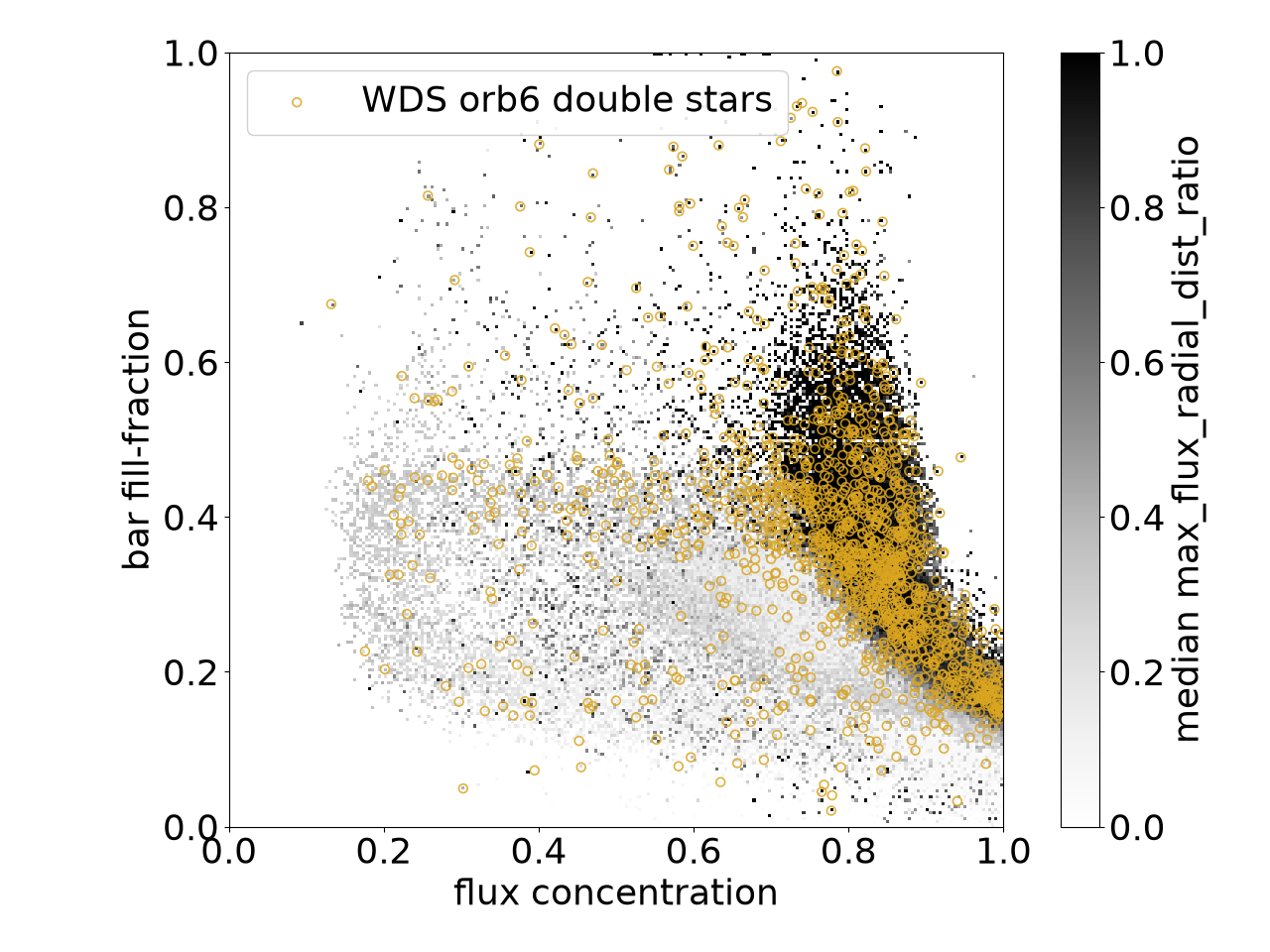}
  \caption{Median \texttt{max\_flux\_radial\_dist\_ratio} as a function of \texttt{flux
  concentration} and \texttt{bar fill-fraction}, for the 117,050 classified sources
  ($\nu_{\rm eff} \geq 1.24\, \mu m^{-1}$, \texttt{flux concentration} $<1.0$,
  \texttt{bar fill-fraction} $>0.0$, $d<300$\,pc). Orange circles mark the 1,490 WDS double stars, of any orbit grade, lying within $3^{\prime\prime}$ of a source in this volume; they concentrate in the high-RUWE branch at
  \texttt{max\_flux\_radial\_dist\_ratio}~$\simeq1$.}
  \label{fig:binaries_method}
\end{figure}

The 5\,\% of sources with the highest classifier score, 5,853 of 117,050,
formed a distinct binary sequence. Against a single-star track built from the
same volume, the reference sample had median $\Delta M_G = 0.00$ mag with
31\,\% of sources more than 0.4 mag below the track; the ranked sample,
restricted to RUWE~$\in[1.4,10)$ for reliable astrometry, had median
$\Delta M_G = -0.44$ mag with 53\,\% more than 0.4 mag below
(Fig.~\ref{fig:binaries_hrd}). The distribution extended toward and beyond the equal-mass binary sequence rather than peaking at $-0.75$ mag, as expected for companions spanning a range of mass ratios.

\begin{figure}
  \centering
  \includegraphics[width=\columnwidth]{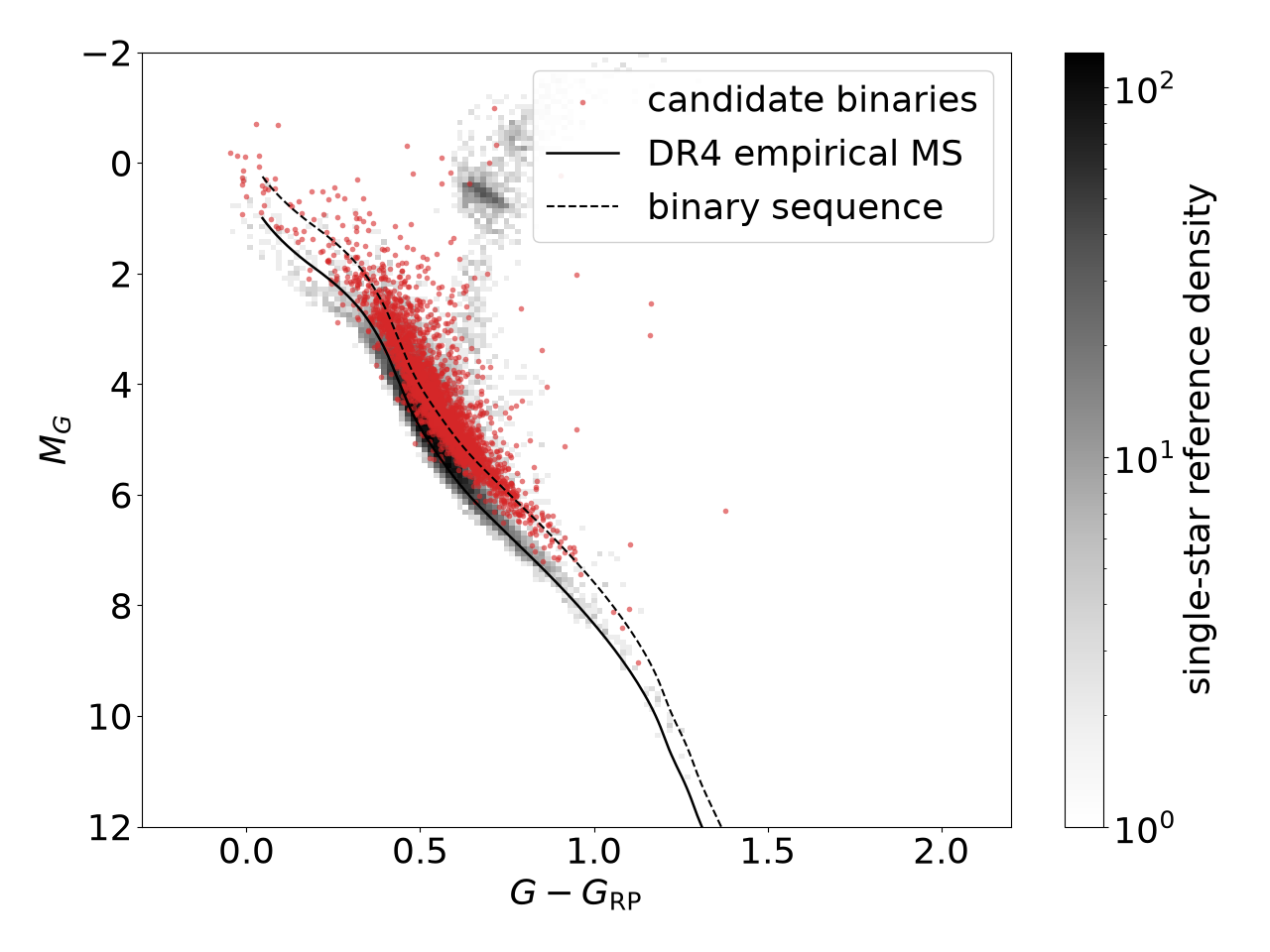}
  \caption{Single-star reference sample (17,756 sources, greyscale Hess
  diagram) and the highest-scoring 5\,\% of the Random Forest (RF) classified sample (5,853
  sources, red) on a colour-magnitude diagram. Both are restricted to
  $d<300$\,pc via parallax; the ranked sample is further restricted to
  RUWE $\in[1.4,10)$ for reliable astrometry (2,840 of the 5,853). Solid
  black: \citet{DR4-DPACP-234} single-star dwarf sequence. Dashed black: the
  same track shifted $-0.75$ mag, the equal-mass unresolved-binary sequence.
  Median $\Delta M_G$ is $-0.44$ mag for the ranked sample and $0.00$ mag for
  the reference sample.}
  \label{fig:binaries_hrd}
\end{figure}

Of the WDS systems with a well-determined orbit, 227 fell in the
highest-scoring 5\,\%, and 65 of these had an available residual image. For
each we evaluated the relative orbit predicted by the published elements over
the mission baseline and overlaid it on the image;
Fig.~\ref{fig:binaries_orbits} shows ten. The predicted track followed the
residual in each case, either sweeping a loop matching a ring-like structure
or tracing a near-straight path between two separated peaks. The residual
images therefore recorded orbital motion, confirming the classification source
by source and independently of every statistic used to produce it.

\begin{figure*}
  \centering
  \includegraphics[width=\textwidth]{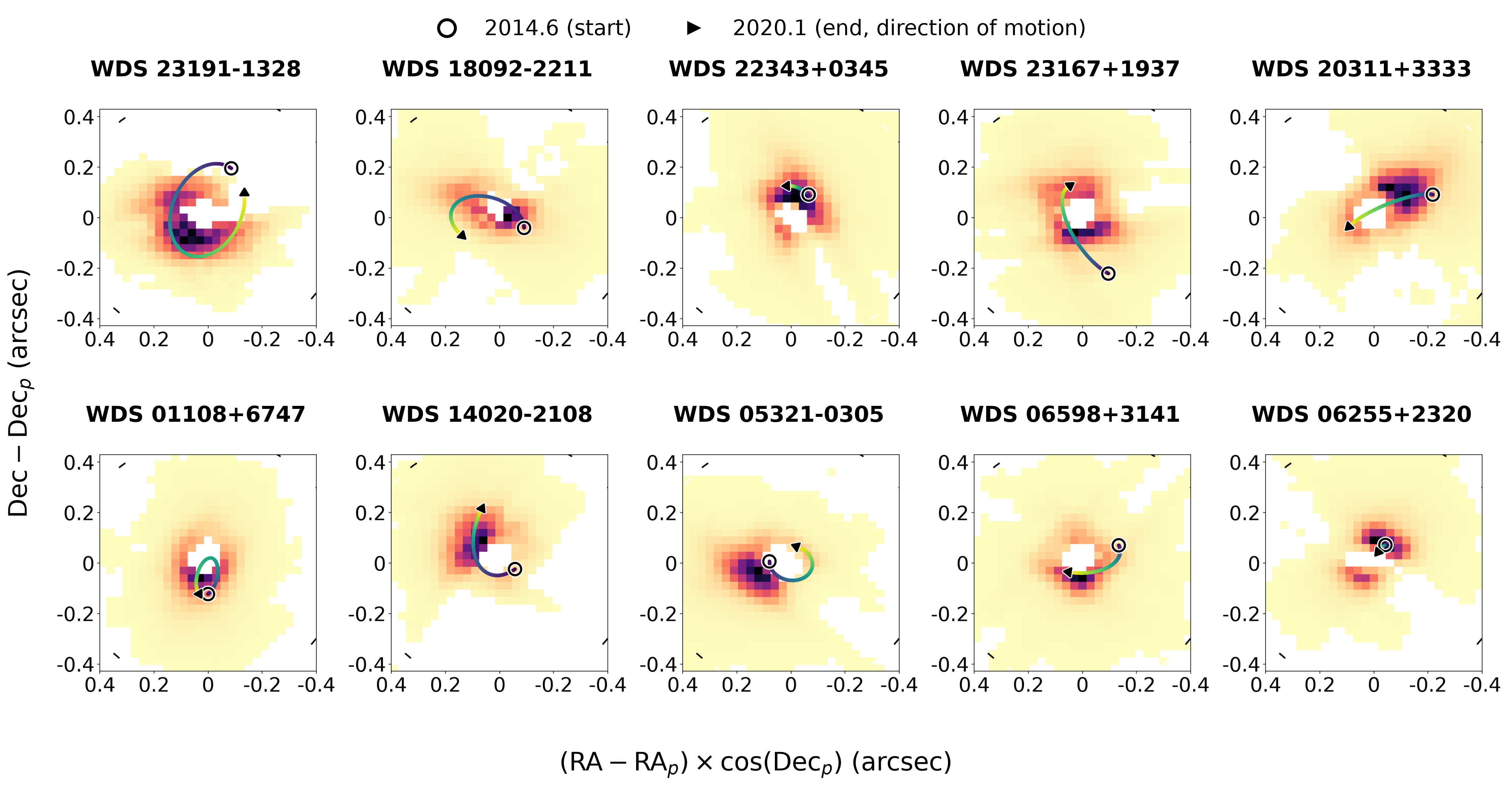}
  \caption{Ten of the highest-scoring classified sources, independently
  confirmed in the WDS Sixth Catalog of Orbits of Visual Binary Stars
  \citep{hartkopf2001}. Each panel
  shows the DR4 residual image with the relative orbit predicted from the
  published orbital elements, evaluated over the nominal Gaia mission baseline
  (2014.6--2020.1). Track colour encodes time on a linear \texttt{viridis}
  scale from 2014.6 (dark purple, open circle) to 2020.1 (yellow, arrowhead
  indicating the direction of orbital motion). Axes give the offset from the
  primary source in arcsec; the horizontal axis is
  (RA$-$RA$_p$)$\times\cos(\mathrm{Dec}_p)$ and the vertical axis is
  Dec$-$Dec$_p$, as in Figs.~\ref{fig:face-on} and \ref{fig:edge-on}. As in
  those figures, pixel values are uncalibrated flux, auto-scaled
  independently per panel.}
  \label{fig:binaries_orbits}
\end{figure*}

These tracks used elements already published in WDS; we did not fit orbits to
the residual images. Fig.~\ref{fig:binaries_orbits} indicates that analysis of
the per-transit image data, rather than the single stacked residual image used
here, could recover orbital parameters for this class of object directly,
including for systems with no published orbit or no prior identification as a
binary. Such an analysis, and a catalogue of the candidates themselves, lie
beyond the scope of this paper given the 5.5 yr baseline currently available,
but merit consideration for DR5, when the baseline covered by this product
will have roughly doubled.

\section{Complementary data}
\label{sec:comp_data}
\begin{figure*}
    \centering
    \includegraphics[width=1.7\columnwidth, trim=0cm 0cm 0cm 0cm, clip]{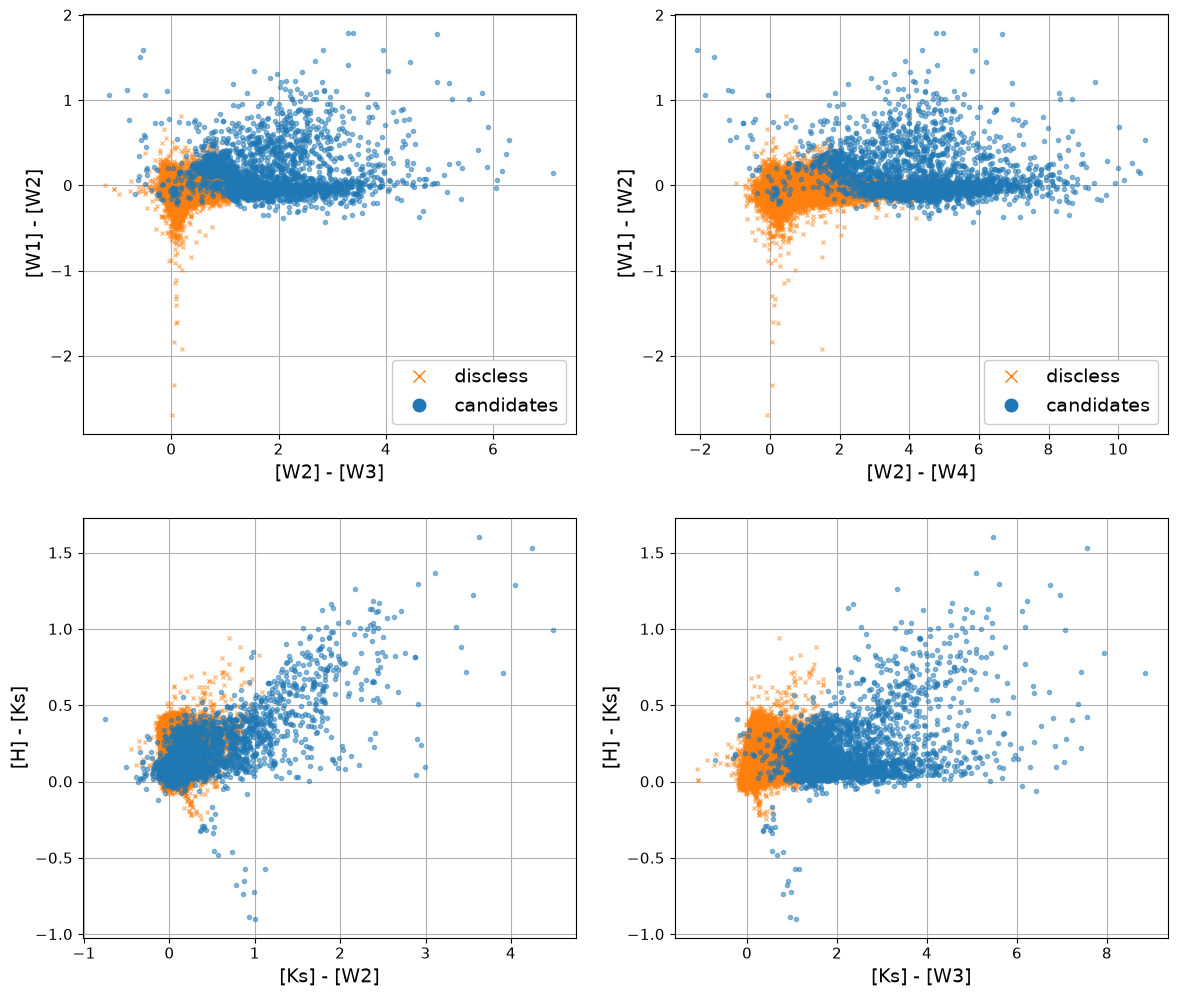}
    \caption{Colour-colour diagrams from the sample described in {\bf Sect.\ref{sec:comp_data}}. According to the criteria outlined
    in that Section, the blue points correspond to sources with colors that indicate the presence of warm
    circumstellar dust.}
    \label{fig:color_color}
\end{figure*}

\begin{figure}
    \centering
    \includegraphics[width=\columnwidth, trim=0cm 2cm 0cm 0cm, clip]{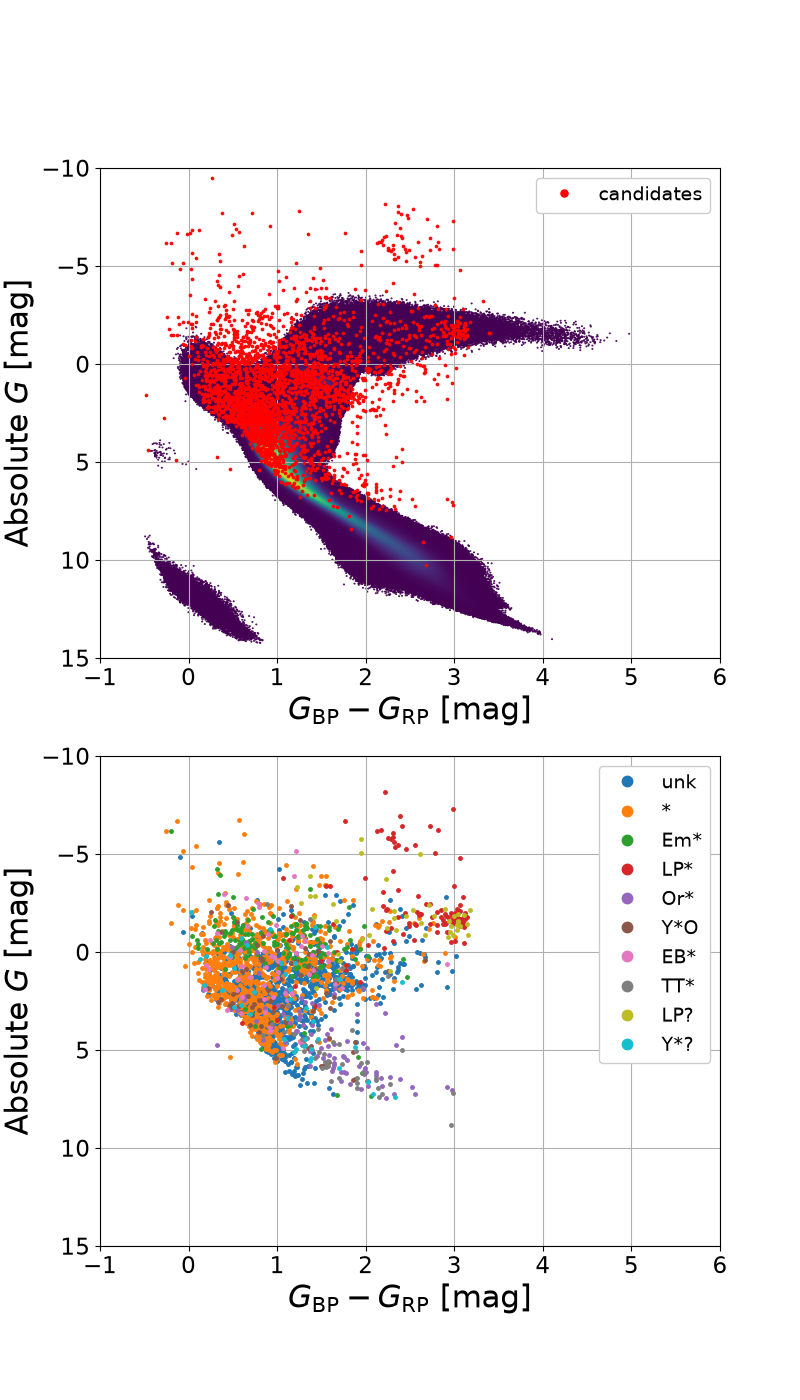}
    \caption{Top: Reference \gaia{} CMD plot (see the Appendix for the associated ADQL query) with
    the candidates (sources whose infrared colours show evidence of circumstellar environment
    and their residual images show extended emission) overlaid in red colour. Bottom: candidates
    as a function of their SIMBAD "otype" (only the top 10 classes, by number of sources, are show).
    Unknown (or empty) otype class are flagged as "unk".
}
    \label{fig:cmd}
\end{figure}

\begin{figure}
    \centering
    \includegraphics[width=1.\columnwidth, trim=0cm 0cm 0cm 0cm, clip]{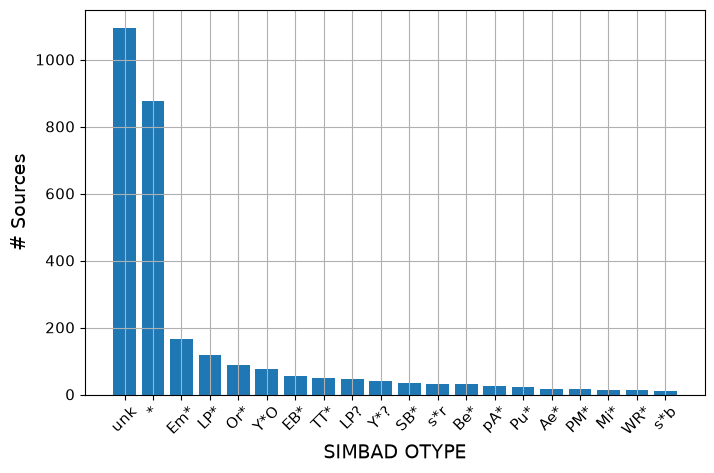}
    \caption{SIMBAD main classification for the top 20 most common types in the
    sample.}
    \label{fig:simbad_otype}
\end{figure}

\begin{figure*}
    \centering
    \includegraphics[width=1.75\columnwidth, trim=0cm 0cm 0cm 0cm, clip]{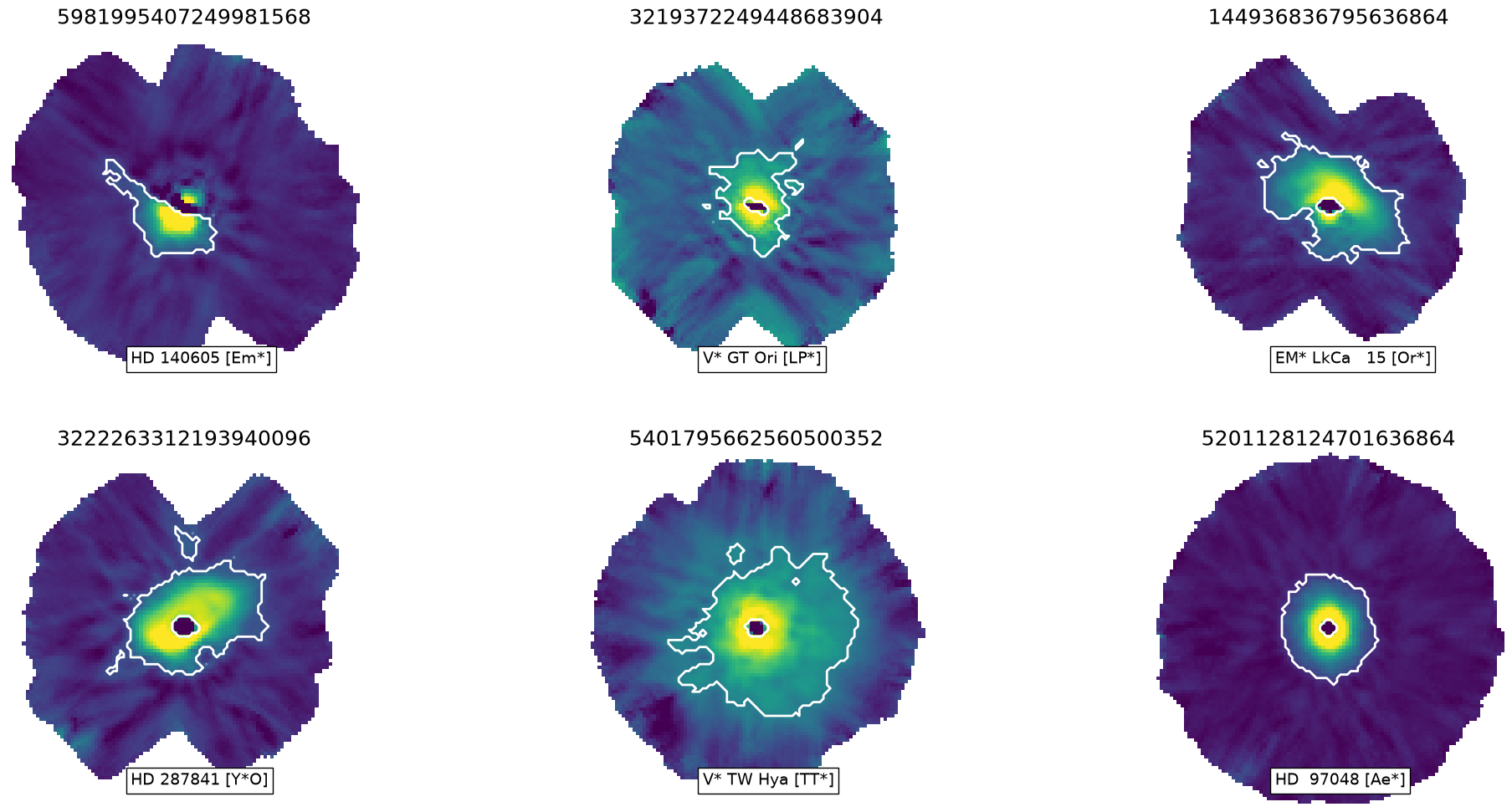}
    \caption{Gallery of most cited objects by selected SIMBAD types included in the sample of residual
    image sources that include evidence of circumstellar material in their infrared colours.}
    \label{fig:hof}
\end{figure*}

While images alone can reveal the overall morphology and geometry of circumstellar environments, 
additional diagnostic tools such as the properties of selected emission lines, astrophysical
parameters such as age or temperature, or colour-colour and colour-magnitude diagrams (CMD's)
are needed to further characterise these objects and determine their nature and evolutionary stage
\citep[e.g., ][]{2012ApJ...750..157C,2013A&A...555A..11E, 2019A&A...622A.149G, 2022A&A...658A..36K}.
We outline below two generic examples that take advantage of the data available at the \gaia{} ESA
Archive\footnote{\href{https://gea.esac.esa.int/archive/}{https://gea.esac.esa.int/archive/}}
to guide the users interested in applying this type of analysis. 

As in previous releases, \gaia{} DR4 provides a wealth of information distributed across multiple tables.
Among these are the astrophysical parameter tables ({\texttt{gaiadr4.ap\_*}}), which contain derived astrophysical quantities as well as measurements of several spectral emission lines. In particular, the {\texttt{gaiadr4.ap\_xp.ew\_espels\_halpha}} field provides the pseudo-equivalent width
of the $\mathrm{H}_\alpha$ line measured from the RP spectra \citep[see details in][]{2026gdr4.reptE..16U}.
This quantity is an indicative of accretion and it is often used to identify and characterise young stellar
objects \citep[see, for example, ][]{2025A&A...699A.145D}, and combined with the stellar
age and spectral type it can be used to identify sources that may be surrounded by a circumstellar
environment detected in the residual images dataset. A key difference with respect to the previous data
release is that this field is not model-subtracted. Negative values indicate lines detected in emission,
while positive values correspond to lines detected in absorption. The ADQL query below shows how
to obtain these parameters for the sample of sources with residual images and $\nu_{\rm eff}>1.24$,
while also subtracting the model estimate of the pseudo-equivalent width of the $\mathrm{H}_\alpha$ line.
This subset, flagged as "subset1", contains 6,828,921 sources:

\begin{verbatim}
SELECT g_source.source_id, 
(ap_xp.ew_espels_halpha - ap_xp.ew_espels_halpha_model)
AS ew_espels_halpha_model_sub,
ap_xp. age_gspphot, 
ap_xp.age_flame, ap_xp.spectraltype_espels
FROM gaiadr4.gaia_source AS g_source
JOIN gaiadr4.all_source_flags AS as_flags
  USING (source_id)
JOIN gaiadr4.all_source_photometry AS as_phot
  USING (source_id)
JOIN gaiadr4.ap_xp AS ap_xp USING (source_id)
WHERE as_flags.has_residual_image = 'True'
AND as_phot.nu_eff > 1.24
\end{verbatim}

To obtain more insights about the residual images sample, we also gathered astrophysical quantities for the
subset of sources that also match the \texttt{Bar fill-fraction}$>0.0$ and \texttt{flux concentration}$<1.0$ filters
(see Sect.~\ref{sec:search_scattered_light}), which results in a "subset2", which contains 832,274 sources. 
Finally, we repeated this exercise for the selected sample of 373 sources with high S/N residual images identified
by eye (flagged as "subset3"). Their histograms are presented in Figs.~\ref{fig:hist_1} and ~\ref{fig:hist_2}.

\begin{figure*}
  \centering
  \includegraphics[width=\textwidth]{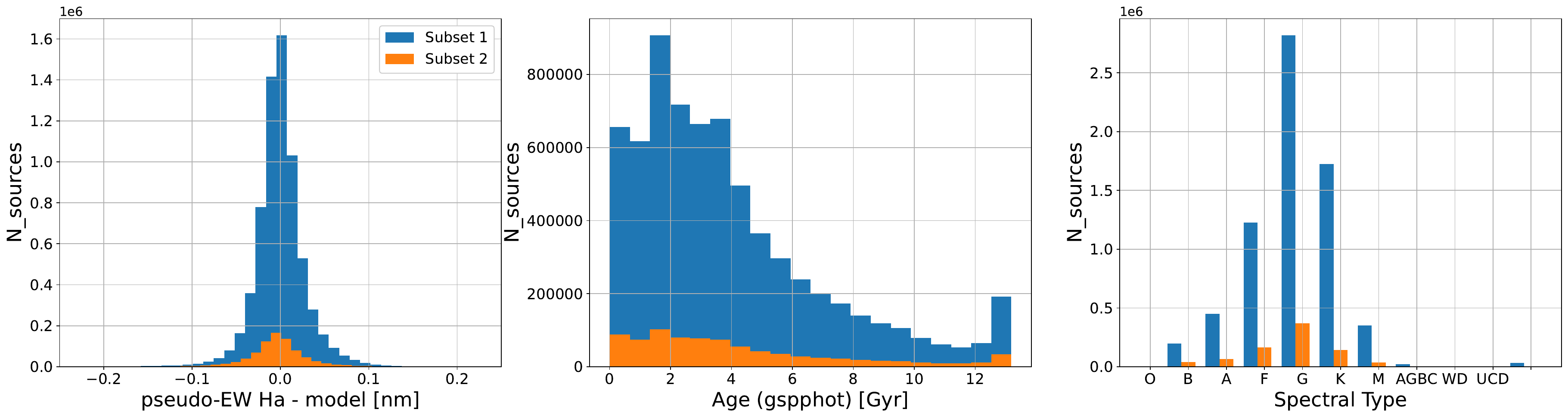}
  \caption{Histogram showing the distribution of the model-subtracted $\mathrm{H}_\alpha$ pseudo-equivalent width,
  age, and Spectral Type, for the different subsets discussed in Sect.~\ref{sec:comp_data}.}
  \label{fig:hist_1}
\end{figure*}

\begin{figure*}
  \centering
  \includegraphics[width=\textwidth]{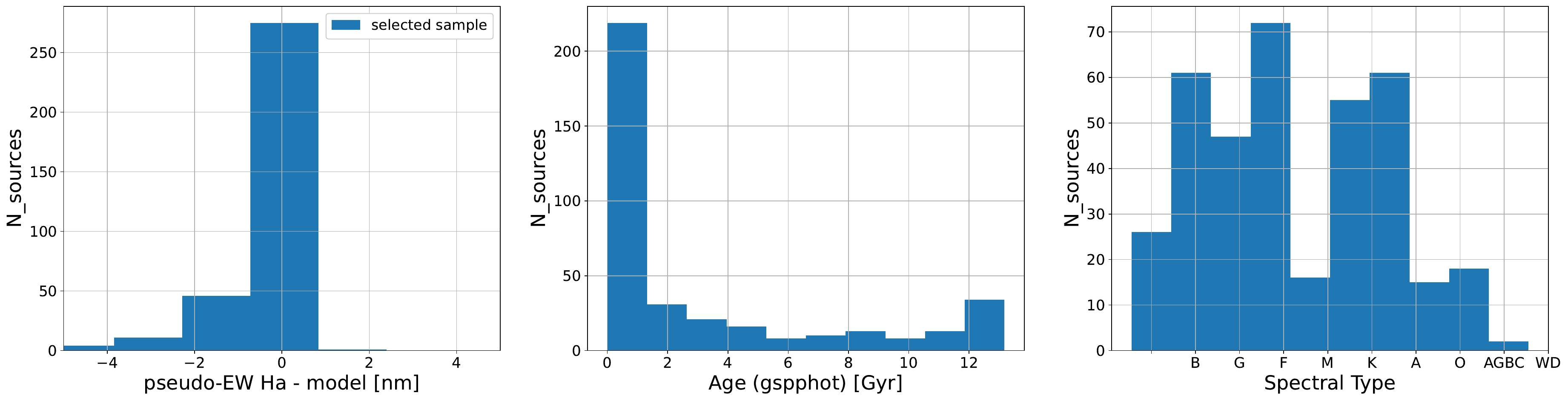}
  \caption{Same as Fig.~\ref{fig:hist_1}, but for the selected 373 sources (subset3) with high S/N described in Sect.~\ref{sec:comp_data}.}
  \label{fig:hist_2}
\end{figure*}

In the second example, we make use of the external catalogues that complement the \gaia{}
data and their associated pre-computed cross-matches \citep{2019A&A...621A.144M, 2022gdr3.reptE..15M}
that are available in the \gaia{} Archive. In particular, we combine the \gaia{} data with the
infrared photometry available in the 2MASS
Point Source Catalogue \citep{2003tmc..book.....C} and the ALLWISE \citep{2014yCat.2328....0C}
catalogue. Since a pre-computed cross-match between \gaia{} DR4 and ALLWISE is not provided
as part of the \gaia{} DR4 release (although it is available for \gaia{} DR3), we rely on
the pre-computed \gaia{} DR4-DR3 cross-match table ({\texttt{gaiadr4.dr3\_neighbourhood}})
to link DR4 sources to their DR3 counterparts. We focused this analysis on the sources included
in the "subset2" sample (introduced in the previous example) that have a Gaia DR3 counterpart. 
This selection was uploaded to the
\gaia{} archive user space, where
it was combined with the catalogues listed above using the ADQL query detailed in the Appendix
(which has been constructed based on the suggestions outlined in the "Combine with other data" Help
content available at the Gaia archive\footnote{{
\url{https://www.cosmos.esa.int/web/gaia-users/archive/combine-with-other-data}{}
}}.) 

To minimise the impact of spurious ALLWISE photometry, we restrict the analysis to sources
that fulfil the following selection criteria:: 
\begin{itemize}
\item W1 $\&$ W2: photometry quality flag = A
\item W3 $\&$ W4: photometry quality flag $=$ A OR B
\item All WISE bands: Photometry error $<0.2$ (mag).
\item W3 $\&$ W4 Confusion flag: only include sources that are not classified as potential spurious detection of an artifacts.
\end{itemize}

This cleaned sample contains 72,820 sources. At this stage, we note that despite the quality criteria
described above, the WISE band 3 and 4 photometry is known to be strongly affected by foreground
and/or background emission \citep[e.g., ][]{2012MNRAS.426...91K}, as well as by confusion by
nearby sources \citep{2020ApJ...891...97D} and therefore we suggest to analyse each source
in detail. 

Next, we applied the four colour-colour selection criteria proposed by \cite{2026A&A...707A.216P}
(and references therein), which are optimised to detect protoplanetary discs. This way we identified
2,947 sources with colours indicative of circumstellar material (see Fig.~\ref{fig:color_color}).
The distribution of these sources in a reference CMD plot is shown in Fig.~\ref{fig:cmd} (the ADQL used
to generate the CMD plot is detailed in the Appendix).

Finally, we queried the SIMBAD\footnote{\url{https://simbad.cds.unistra.fr/simbad/sim-fbasic}}
service using the Astroquery.Simbad\footnote{\url{https://astroquery.readthedocs.io/en/latest/simbad/simbad.html}}
package to fetch information about the different types of objects included in this sample of residual image
sources with evidence of circumstellar material. The results of this query reveal a heterogeneous sample that
is dominated by "unknown" sources and emission line stars, but that also includes long period stars, Young Stellar 
Objects, T Tauri Stars, and more (see Fig.~\ref{fig:simbad_otype}). The residual images associated to the
sources with the highest number of citations for an arbitrary sample of SIMBAD classes is shown in Fig.~\ref{fig:hof} (excluding those affected by the systematics described in Sect.~\ref{sec:systematic_images}).

\section{Discussion}
\label{sec:disscussion}

\begin{figure}
    \centering
    \includegraphics[width=\columnwidth]{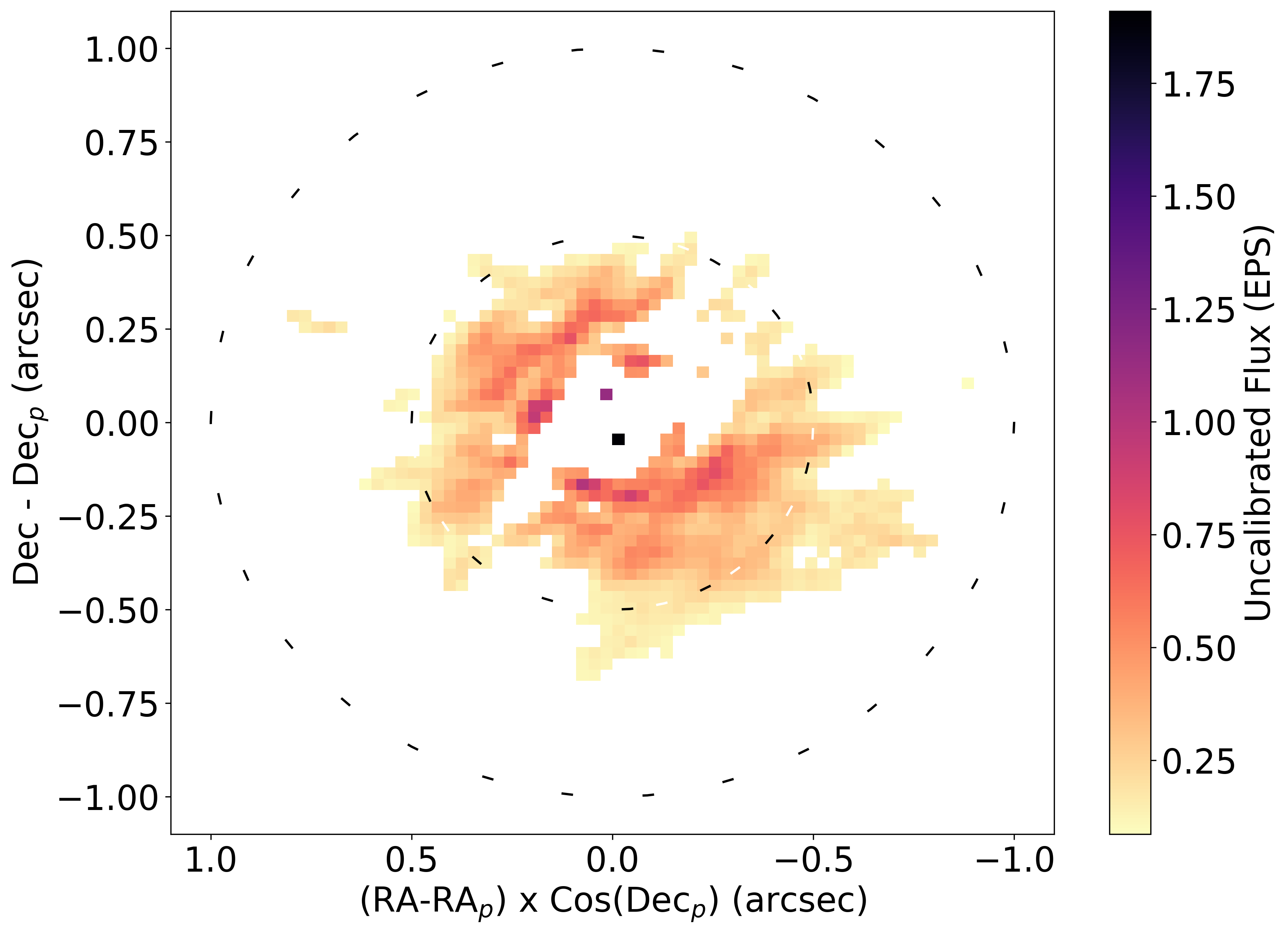}
    \caption{Residual image of 3C~273; pixels with an S/N~$\ge5$ are plotted.} %
    \label{fig:3c273}
\end{figure}
When \gaia{} was launched in 2013 it was never envisaged that it would or could be used to obtain scattered light
images of the faint circumstellar environments that are present around different stars.
Indeed, it was only after the release of DR3 during the cycle~4 processing that it was demonstrated that this was actually possible.
That it is at all is a testament to the quality of the \gaia{} data processing and of \gaia{} itself.
The catalogue of residual images we have presented in this paper, was therefore the first time our analysis 
was applied to the all of the $\gtrsim 7$~million sources selected for processing.
Consequently, we wished to rigorously investigate the quality and reliability of the resultant product.
To this end, we investigated the performance of the generation of the residual images, looking for evidence of systematic residuals.  
Knowledge of the \gaia{} PSFs was revealed to be crucial.
Where this knowledge is limited, performance suffers as evidenced by systematic residuals in the images belonging to extremely red sources.
Indeed, as we discovered, a sufficient number of observations belonging to a time period when the performance of the PSF was degraded was enough to leave systematic residuals in these images. 
While we have thoroughly examined this data-set, we cannot exclude the possibility of further more localised systematics.
Additionally, we assessed the sensitivity of the residual images, through the injection of point sources into the AF window level data used for their construction.
The sensitivity of the residual images is limited by the subtraction of the primary source flux, as revealed by how the sensitivity threshold is relative to the magnitude of the primary and the radial distance from it.
Our investigations implied that the errors associated with the residual images could be underestimated.
Consequently, we took a conservative approach when searching for candidates of diffuse or scattered light.
We provide a visually inspected list of candidates containing significant emission, the \texttt{source\_id}s of which are in Table~\ref{tab:visual_dl} in Appendix~\ref{appdx:visual}. 
Additionally, for user convenience, images of these candidates are available at \url{https://www.cosmos.esa.int/web/gaia/dr4-quick-look-images-and-supplementary-data-for-373-diffuse-light-candidates/} to allow users a quick review of their visual appearance. Also available from the same link is a table containing additional useful information for each candidate, an excerpt of this table is shown in Table~\ref{tab:extra_data_inc_simbad}.
Our significance restrictions mean that our list of candidates is not exhaustive. Indeed, we know of interesting objects which fail to meet our criteria.
In particular the residual image of the visually brightest quasar, 3C~273, is shown in Fig.~\ref{fig:3c273}, but here the threshold S/N for plotting image pixels is reduced to S/N$\ge5$. 

Non-blind approaches to finding candidates containing scattered light are also possible, as we demonstrated by finding the union of sources with infrared excess in the ALLWISE photometry and evidence for extended emission given the residual image data, and additionally with the use of \gaia{} DR4 astrophysical quantities.

While the original goal was the imaging of scattered light, it is likely that this product will find other uses. 
We discovered one of these uses, in our investigations, when as a further test of the residual images, we investigated the enhanced-RUWE branch identified in the \texttt{flux-concentration} -- \texttt{bar-fill-fraction} plane (Sect.~\ref{sec:search_scattered_light}). 
A classifier was trained on the residual-image statistics to separate independently orbit-confirmed binaries, from the WDS Sixth Catalog of Orbits, from a single-star reference sample.
Applied within $d<300$\,pc, the classifier's highest-ranked sources form a binary sequence offset from the single-star track on the colour-magnitude diagram, and for a subset of these the orbital motion predicted from the published WDS elements is directly recovered in the residual image itself.
This demonstrates that the data used to search for diffuse light also resolves a population of binaries close to the angular resolution limit of \gaia, and one largely inaccessible to \gaia{}'s own non-single-star processing.

As previously discussed, the residual image product was not part of the original plan for the \gaia{} data analysis.
Consequently, the time available for the development and production of this product did not allow for the discovery of the statistics whose utility we have demonstrated in this paper prior to the final deadline for the data model definitions.
These statistics are therefore not available as part of the data release, but are computable from the delivered residual image product.
A Jupyter notebook is available from \url{https://github.com/dlh40/GaiaDR4ResidualImages}. This shows how these statistics may be evaluated as well as how the residual images can be retrieved from the \gaia{} Archive.

The residual image product provided as part of DR4, is a rich data set which contains images of protoplanetary discs, debris discs, dusty envelopes around evolved stars, and binaries at the limits of the \gaia{} resolution.
While its full sky coverage makes it by far the largest survey of its kind to date.
Finally, it would be remiss of us not to point out the potential of this analysis on the eventual DR5 data.
Here we would have almost double the data for every source.
This and improvements in the PSF models could result in significant gains in the quality and depth of the residual images.

\begin{acknowledgements}
This work presents results from the European Space Agency (ESA) space mission {\it Gaia}. {\it Gaia} data are being processed by the {\it Gaia} Data Processing and Analysis Consortium (DPAC). Funding for the DPAC is provided by national institutions, in particular the institutions participating in the {\it Gaia} Multilateral Agreement (MLA). The {\it Gaia} mission website is \url{https://www.cosmos.esa.int/gaia}. The {\it Gaia} archive website is \url{https://archives.esac.esa.int/gaia}. The detailed list of acknowledgements for the {\it Gaia} mission and data processing can be found in \citet{DR4-DPACP-297} and at \url{https://gea.esac.esa.int/archive/documentation/GDR4/Miscellaneous/sec_acknowl}. Instructions for how to acknowledge the use of {\it Gaia} data are given at \url{https://www.cosmos.esa.int/web/gaia-users/credits}.
This work has been financially supported by the United Kingdom Space Agency, through the following grants to the University of Cambridge, ST/W002469/1, ST/X00158X/1, ST/Z000459/1.
This work used IRIS computing resources funded by the Science and Technology Facilities Council (UK).
This research has made use of the SIMBAD database, CDS, Strasbourg Astronomical Observatory, France
\end{acknowledgements}
\bibliographystyle{aa} 
\bibliography{diffuse_pipe} 
%
\begin{appendix} 

\section{Supplementary content}
\label{appdx:adql}
ADQL Query used in Sect.~\ref{sec:comp_data}. Replace user\_<user>.<utable\_name> by the
\gaia{} ESA Archive user name and table name as needed:
{\footnotesize
\begin{verbatim}
SELECT inp.*, tmass.tmass_oid, 
tmass.designation AS tm_designation, tmass.j_m, tmass.h_m,
tmass.ks_m, tmass.ph_qual AS tm_ph_qual, 
wise.allwise_oid, wise.designation AS w_designation,
wise.w1mpro, wise.w2mpro, wise.w3mpro, wise.w4mpro,
wise.w1mpro_error, wise.w2mpro_error, wise.w3mpro_error,
wise.w4mpro_error, wise.cc_flags, wise.ext_flag,
wise.var_flag, wise.ph_qual
FROM user_<user>.<utable_name> As inp
JOIN gaiadr3.tmass_psc_xsc_best_neighbour AS xmatch 
 ON inp.dr3_source_id = xmatch.source_id
JOIN gaiadr3.tmass_psc_xsc_join AS xjoin
  ON xmatch.original_ext_source_id = xjoin.original_psc_source_id
JOIN gaiadr1.tmass_original_valid AS tmass
   ON xjoin.original_psc_source_id = tmass.designation
JOIN gaiadr3.allwise_best_neighbour AS xmatch_wise
 on inp.dr3_source_id = xmatch_wise.source_id
JOIN gaiadr1.allwise_original_valid AS wise
  ON xmatch_wise.original_ext_source_id = wise.designation
\end{verbatim}
}

ADQL Query used to create the reference CMD shown in Fig.~\ref{fig:cmd}
(it finishes in roughly one hour and samples the full {\texttt{gaiadr4.gaia\_source}} catalogue):
{\footnotesize
\begin{verbatim}
SELECT (phot_g_mean_mag - 5*log10(1000./parallax) + 5)
    AS abs_g, bp_rp
    FROM gaiadr4.gaia_source
    WHERE parallax_over_error > 10 AND ruwe <1.25
    AND phot_g_mean_flux_over_error > 50
    AND phot_rp_mean_flux_over_error > 20
    AND phot_bp_mean_flux_over_error > 20
    AND ag < 1
\end{verbatim}
}

\section{Candidate diffuse light sources}
\label{appdx:visual}
\scriptsize
\onecolumn
\setlength\LTcapwidth{\textwidth}
\begin{longtable}{llllll}
\caption{The \gaia{} DR4 SourceIDs of all visually inspected residual images with diffuse light emission.}
\endfirsthead
\endhead
\hline \noalign{\smallskip}
\hline \noalign{\smallskip}
SourceID & SourceID & SourceID & SourceID & SourceID & SourceID \\
\hline \noalign{\smallskip}
40063115637279744 & 2039761955515806848 & 3314508626912857472 & 4207586980945067648 & 5407536006622793984 & 5977447822843189120 \\
48058592395097856 & 2046960217647438720 & 3326715851681467904 & 4240112390324832384 & 5411404225965521024 & 5980312153712901888 \\
48192969034959232 & 2061430134240761728 & 3336373549503587200 & 4252449701157768960 & 5498909546046688256 & 5982979264021123968 \\
57983334103928960 & 2062449175373409152 & 3340856533286969600 & 4254801212899505408 & 5519008992262632320 & 5993693004064371712 \\
120423461276362496 & 2066940886514158848 & 3349288614945575680 & 4256260466614300928 & 5519958046904775552 & 5995177933191206016 \\
120746928149657856 & 2067031939819593600 & 3355088366983728128 & 4260271931711082240 & 5520238967817034880 & 5996151172781298304 \\
144936836795636864 & 2067727788940487424 & 3362175922014398720 & 4262105710944480256 & 5520741826895416704 & 5996319634267525888 \\
145213187879627776 & 2068391795183876352 & 3373611117822105472 & 4264130225435391616 & 5520949222275945728 & 5997022192152593664 \\
148449913884294528 & 2068392276220214272 & 3388902129107252992 & 4265817146810130432 & 5526376274227119232 & 5997490206145065088 \\
151262700852297728 & 2072769054079863040 & 3403535563721314944 & 4275724472431658752 & 5528465410736819456 & 5998929432518634880 \\
156907907082740480 & 2075897336442264832 & 3406081865148861440 & 4304140835063746688 & 5529382678312344704 & 6010021718115003136 \\
156917493449670656 & 2129011135399659008 & 3410392015152613760 & 4305399191770339840 & 5533427747232584192 & 6010135758090335232 \\
157010573981545344 & 2162235662383047040 & 3416747570320423552 & 4315620595459907456 & 5543639397065153536 & 6017963658099477504 \\
159965197946584320 & 2162640694986420480 & 3431894343721892352 & 4316414168016282624 & 5544432522903057152 & 6026826447672231680 \\
164551162164119424 & 2167591280437990656 & 3441692671653970688 & 4317663655539074688 & 5593758504305940608 & 6028075282429698176 \\
180587431880717056 & 2168724013630822784 & 3443835551101115008 & 4318785810234714752 & 5636099047820103424 & 6028111016549751424 \\
216711237870475904 & 2168958901098918528 & 3589047952995134720 & 4318934003785783680 & 5668874905325843456 & 6033785806546839936 \\
255225480926107392 & 2174675983613228032 & 3704116483406003072 & 4375733198228433664 & 5683058532308562176 & 6034584803576395648 \\
413113426537060096 & 2178395219136276352 & 3788438820413572608 & 4457218245479455744 & 5698817012142459136 & 6035606597786562048 \\
422941033260805504 & 2189601372919260160 & 4035907203854415488 & 4470790101628029440 & 5707613169577769600 & 6038520956430662144 \\
427000155316002048 & 2206513437999356800 & 4038155846929632384 & 4482121324862387968 & 5710832848862770432 & 6049118388788178816 \\
430707601141581952 & 2210103485201351936 & 4042549284875479296 & 4504158527205711104 & 5794858077215766656 & 6049142410542091648 \\
433515788197481984 & 2218012031823081856 & 4043047642896333440 & 4512807594894454912 & 5818023039182441600 & 6049152267490979072 \\
511165811916350336 & 2223441007923049600 & 4043110207604376960 & 4579182637944779264 & 5822458022416453120 & 6050056482664014976 \\
513671461473684352 & 2229359472855896832 & 4043901443659288448 & 4580154606223711872 & 5824126771840487936 & 6050218523189626624 \\
518137024874338048 & 2270057483439969408 & 4044109251362185088 & 4594497834189213184 & 5828396274235237888 & 6050951072812273664 \\
527956488340229632 & 2272171809942575104 & 4044520262548753152 & 4654621505126284288 & 5831295999979910656 & 6052943383583066880 \\
541795319640750720 & 2272250631180311296 & 4045698423617983488 & 4655158131209278464 & 5835842751094231808 & 6059122810733714432 \\
551474595378400000 & 2281099122804000384 & 4048165418472228480 & 4706535084055981568 & 5836625023649337984 & 6060828565581083264 \\
565507868441719424 & 2281640494842166528 & 4049298774447239424 & 4785754415801814400 & 5836666564480769280 & 6063703586653222144 \\
818084995217230592 & 2283081473548728704 & 4050050153205129984 & 4951343581363764736 & 5844296281847839232 & 6070128028770373888 \\
889186258955085440 & 2637661878876647168 & 4051005972401915520 & 5199981334076455680 & 5849170829222383744 & 6076326701687231872 \\
958875195708496384 & 2689907613412371712 & 4056598878823500288 & 5200035927402217088 & 5849958457554834304 & 6079490168425944448 \\
1217707925171095040 & 2920462587441265536 & 4059381678489101056 & 5201128124701636864 & 5849962851220246016 & 6079563212927574528 \\
1299564195037054592 & 2931060543803390336 & 4062962650299888640 & 5201179389431267584 & 5854897321965963264 & 6084869868362934144 \\
1367102319545324288 & 2931756259785199744 & 4065191326058484352 & 5201199348142249216 & 5857807836679775872 & 6102199477284607872 \\
1421976952022347264 & 2982310567473274496 & 4065456681929435264 & 5201226389256838528 & 5857811238294426752 & 6110141563309613056 \\
1718447171391422464 & 2999967452909563136 & 4067977248006532864 & 5201350015597394944 & 5859013996583199616 & 6139566040653797504 \\
1720138697015345024 & 3005222633152619904 & 4089540315905820544 & 5201360671411974912 & 5860803662284763392 & 6199395656645838976 \\
1822346278591918336 & 3011245246750171264 & 4090158894279595904 & 5201388292344009984 & 5861762230260087936 & 6242970711201462144 \\
1829139027066224640 & 3014390365402220544 & 4091447315744020096 & 5233604915060520576 & 5861787965707297920 & 6243393817024157184 \\
1831206143283711104 & 3014768112068651648 & 4093689116883710592 & 5237215367676211072 & 5864468055290145792 & 6243839046209540864 \\
1836195688380634368 & 3014890093437477120 & 4098681930454809216 & 5240643988513310592 & 5869845594859880064 & 6244295760151546624 \\
1869422453048750336 & 3015637177227123072 & 4099619470274753408 & 5250393667337774336 & 5870113880062711552 & 6245582772869338368 \\
1928947916617848960 & 3017266168126793984 & 4104202784495218432 & 5253002808461375232 & 5871219095396562048 & 6248832413846579840 \\
1940007629203685760 & 3017347673735214592 & 4104509513893397760 & 5256807737168546048 & 5873625204766490240 & 6448785024330499456 \\
1958757291756223104 & 3017360799155290368 & 4104727698224345728 & 5258349561694308096 & 5874676780239373696 & 6649005065254270208 \\
1961583895634027008 & 3017364059023817600 & 4105443931337106560 & 5258914706349974656 & 5893945588395282304 & 6719035052475592576 \\
1974431031868035840 & 3017364063330467072 & 4107938581416858624 & 5263677657578479488 & 5896479309853592448 & 6719682806573726976 \\
1976697988636667136 & 3019769863480179968 & 4108644094240294528 & 5305961228353470080 & 5899715786733345536 & 6724009659719663872 \\
1977807155344583552 & 3086522245196118400 & 4114949479866709376 & 5327362126977834880 & 5916768838440511744 & 6725658549212554496 \\
1979222432974084480 & 3100007377355258112 & 4116355136764369024 & 5335220267909593216 & 5917195002285834240 & 6729805803970686592 \\
1981413759654971008 & 3152719334880801920 & 4128590918794710272 & 5335675087769798272 & 5923760667266961408 & 6731011315385156224 \\
1990060353443655808 & 3213014868922447232 & 4136944866387751552 & 5335709477519159936 & 5928675582979093376 & 6731200706257840384 \\
2001764036252208512 & 3214667817149767296 & 4145628293826434176 & 5338054224765931648 & 5933514606761839872 & 6731210258265107584 \\
2005246464463628800 & 3217599832408459136 & 4148783445520192256 & 5343168568718268800 & 5943637844655784448 & 6736747708089687936 \\
2006425553228658816 & 3219190589510786176 & 4152599133132654720 & 5343237936710598144 & 5946845601071213696 & 6871175064823382912 \\
2013665837300984064 & 3220927405566313216 & 4159831681956533888 & 5345011040956367104 & 5951744578226353408 & 6877824567550336896 \\
2015785313459952128 & 3222263312193940096 & 4161796857143755264 & 5350347383221980032 & 5954845299752554240 &  \\
2018933627566352640 & 3237512159786454272 & 4162959693758887424 & 5357133839539908480 & 5958869413582857472 &  \\
2023932149190953600 & 3240291969995693440 & 4172337943816530432 & 5360965813670462592 & 5962726736542626048 &  \\
2033763428091006720 & 3289902690554574464 & 4201299900429778176 & 5365229101283850496 & 5969267426313972224 &  \\
2034134414507432064 & 3304172564776041728 & 4205259177433239808 & 5401795662560500352 & 5971700984802673792 &  \\
\hline \noalign{\smallskip}
\label{tab:visual_dl}
\end{longtable}

\twocolumn

\begin{table*}
\caption{Excerpt from the table that contains the 373 sources with obvious detections (as inspected by eye), with a Gaia DR3 counterpart. Note that for displaying purposes, the significant figures have been trimmed. The "source\_id", "ra", "dec", "parallax", "phot\_g\_mean\_mag" and "ruwe" columns are extracted from the Gaia DR4 main catalogue ("gaiadr4.gaia\_source"), whereas the "main\_id" and "otype" columns were extracted from the SIMBAD service (using the Gaia DR3 counterpart designation to do the match).}
\footnotesize
\begin{tabular}{cccccccc}
\hline\hline
source\_id & ra & dec & parallax & phot\_g\_mean\_mag & ruwe & main\_id & otype \\
 & deg & deg & mas & mag &  &  &  \\
\hline
5200035927402217088 & 177.3817 & -78.8503 & 9.895 & 11.960 & 1.493 & V* DZ Cha & TT* \\
3410392015152613760 & 69.1284 & 18.7042 & 7.316 & 9.912 & 1.146 & HD 285893 & TT* \\
3441692671653970688 & 84.6651 & 27.3524 & 8.716 & 12.694 & 1.230 & UCAC4 587-019214 & Y*? \\
541795319640750720 & 42.1735 & 69.5919 & 0.995 & 10.457 & 1.106 &  &  \\
1928947916617848960 & 342.4402 & 39.4269 & 2.308 & 11.678 & 1.256 & TYC 3218-2319-1 & * \\
1990060353443655808 & 342.9121 & 51.8451 & 0.139 & 12.324 & 1.421 & LS III +51   42 & Em* \\
5997490206145065088 & 242.1279 & -38.4742 & 6.428 & 10.697 & 1.847 & IRAS 16051-3820 & Or* \\
565507868441719424 & 16.1896 & 79.4462 & 0.177 & 10.986 & 1.040 &  &  \\
48058592395097856 & 67.0270 & 19.6018 & 4.594 & 9.951 & 1.105 &  &  \\
5896479309853592448 & 212.6620 & -55.0075 & 0.172 & 10.328 & 1.142 & CD-54  5573 & pA* \\
6063703586653222144 & 202.4626 & -56.1149 & 0.283 & 10.743 & 1.102 & CD-55  5174 & pA* \\
216711237870475904 & 56.4512 & 32.4033 & 3.168 & 11.444 & 1.166 &  &  \\
6731200706257840384 & 285.4201 & -36.8762 & 6.453 & 9.185 &  & V* TY CrA & Ae* \\
5520741826895416704 & 121.5262 & -44.3751 & 2.337 & 10.669 & 0.985 & TOI-610 & Y*O \\
5698817012142459136 & 120.6696 & -24.0785 & -0.041 & 10.619 & 5.243 & IRAS 08005-2356 & AB* \\
3326715851681467904 & 100.1860 & 9.8006 & 1.387 & 12.818 & 6.281 & EM* LkHA   25 & Ae* \\
4107938581416858624 & 259.5484 & -27.9840 & 0.081 & 12.653 & 1.046 & 2MASS J17181161-2759023 & LP* \\
3443835551101115008 & 89.1412 & 30.3876 & 1.484 & 11.586 & 1.758 & IRAS 05533+3022 & LP? \\
40063115637279744 & 58.4081 & 15.0943 & 4.384 & 10.564 & 0.970 &  &  \\
2229359472855896832 & 334.2253 & 70.0625 & 2.641 & 11.415 & 1.253 & V* BO Cep & Ae* \\
\hline
\end{tabular}
\label{tab:extra_data_inc_simbad}
\end{table*}

\end{appendix}
\end{document}